\documentclass[reqno]{amsart}
\usepackage{amssymb}
\usepackage{hyperref}
\usepackage{graphicx}
\usepackage{booktabs}
\usepackage{multirow}

\newtheorem{theorem}{Theorem}[section]
\newtheorem{proposition}[theorem]{Proposition}
\newtheorem{lemma}[theorem]{Lemma}
\newtheorem{corollary}[theorem]{Corollary}

\theoremstyle{definition}
\newtheorem{definition}[theorem]{Definition}

\theoremstyle{remark}
\newtheorem{remark}[theorem]{Remark}

\numberwithin{equation}{section}

\begin{document}

\title[Plancherel formula and discrete Fourier transform]
{Plancherel formula for repulsive Robin Laplacians on Weyl alcoves and discrete Fourier transform for Macdonald spherical functions}

\author{Jan Felipe van Diejen}

\address{
Instituto de Matem\'aticas, Universidad de Talca,
Casilla 747, Talca, Chile}

\email{diejen@utalca.cl}

\author{Erdal Emsiz}

\address{Delft Institute of Applied Mathematics, Delft University of Technology, P.O. Box 5031, 2600 GA Delft, The Netherlands}
\email{e.emsiz@tudelft.nl}

\subjclass[2020]{Primary: 35J05, 33D52; Secondary: 17B22, 17B67, 20F55, 33D80, 35C05, 35J25, 35P10, 35Q40, 43A90, 81R12, 82B23}
\keywords{Laplace operator, Helmholtz equation, Robin boundary conditions, Weyl alcove, Plancherel formula, affine Weyl group, Macdonald spherical functions, discrete Fourier transform, Kac--Peterson modular $S$-matrix, orthogonality relations, Bethe Ansatz, Gaudin--Korepin norm formula, Lieb--Liniger model}

\thanks{This work was supported in part by the Agencia Nacional de Investigaci\'on y Desarrollo (ANID), through
FONDECYT Grant \# 1250427.}

\begin{abstract}
Let $R$ be a reduced irreducible affine root system whose gradient root system is reduced (i.e. $R$ is not of type $A^{(2)}_{2n}$ in the notation of Kac).
We present an explicit discrete Fourier transform at a positive integral level $c$ whose kernel is built from the Macdonald spherical functions associated with $R$.
The key to the proof of the corresponding inversion formula is a novel finite-dimensional orthogonality relation for these Macdonald spherical functions, which constitutes an affine analog of Macdonald's classical orthogonality relation.
For vanishing values of the parameters of the Macdonald spherical functions, it reduces to the unitarity of the Kac--Peterson modular $S$-matrix (and of its twisted counterpart), of which our results thus provide a parametric deformation.
In the continuum limit $c\to\infty$, we arrive at an explicit Plancherel formula for the repulsive Robin Laplacian on the corresponding Weyl alcove. This confirms in particular a conjectured norm formula of Gaudin--Korepin type for the Bethe Ansatz eigenfunctions of the generalized Lieb--Liniger model associated with the affine Weyl group of $R$.
\end{abstract}

\maketitle

\section{Introduction}\label{sec1}
It is well-known that the solutions of the Helmholtz equation, which encode the spectral theory of the Laplacian, depend strongly on the geometry of its domain and the conditions at the boundary  \cite{gre-ngu:geometrical,buc-fre-ken:robin}. Here the focus will lie on a relatively elementary setup of the Laplacian  inside a (compact convex) polytope of full dimension in  an ambient Euclidean vector space; the boundary conditions at the faces will be assumed of repulsive Robin type (which includes in particular the standard Dirichlet and Neumann type boundary conditions via parameter degenerations).  Unless the polytope is a hyperrectangle (so separation of variables applies),  the eigenvalues and eigenfunctions of this class of spectral problems are in general not known explicitly in closed form,  even for very straightforward  polygons in the plane
such as triangles \cite{lau-siu:triangles}.   
However,  in the special situation that the polytope happens to be a Weyl alcove, i.e. if the polytope is crystallographic in the sense that it constitutes a fundamental domain for the action of an affine Coxeter group generated by the orthogonal reflections across the boundary hyperplanes giving rise to a tessellation of the ambient Euclidean vector space, then explicit  solutions of the corresponding spectral problems both in the case of Dirichlet and Neumann boundary conditions are available in terms of (anti-)symmetric  superpositions of plane waves \cite{ber:spectres}
(cf. also \cite{row:crystallographic} for  a comprehensive account of the current state of the art  concerning the spectral analysis of the Dirichlet Laplacian inside the Weyl alcove). Following
standard terminology, we will from now on refer to the corresponding Coxeter group as the affine Weyl group.

In the planar situation a basic example of a Weyl alcove is the equilateral triangle; the corresponding affine Weyl group is of type $\tilde{A}_2$ (in the notation of \cite[Chapter 4]{hum:reflection}) and is generated by the orthogonal reflections across the three boundary lines. The study of the pertinent Dirichlet and Neumann problems for the Helmholtz equation has a very long history in this particular instance, going back all the way to Lamé \cite{mcc:laplacian,lam:memoire,pin:eigenvalues,pin:completeness}. 
In fact Lamé already obtained part of the eigenstructure for Robin boundary conditions as well, again in terms of trigonometric eigenfunctions \cite[p.~5]{mcc:laplacian}, even though a full analysis of the corresponding spectral problem for the Laplacian on the equilateral triangle is of recent vintage \cite{fok-kal:eigenvalues,mcc:laplacian,rud-wig:robin}.

A superposition of plane waves solving the Helmholtz equation in the Weyl alcove with Robin boundary conditions was derived in  \cite{bus-die-maz:norm,ems-opd-sto:periodic}.
The completeness of these solutions  in the Hilbert space of  square-integrable functions on the Weyl alcove was demonstrated in \cite{ems:completeness} for the repulsive parameter regime.
To determine an explicit Plancherel formula for the pertinent Robin Laplacian,  it  suffices at this point to establish the orthogonality of the eigenfunctions in question 
and to compute their quadratic norms (which produces the Plancherel measure); a conjectural formula for these norms can be found
in \cite[Conjecture 6.2.4]{ems:affine},  cf.  also \cite[Section 2]{ems:completeness}.  A technical obstacle for proving orthogonality is that it has turned out to be hard to rule out possible degeneracies in the  spectrum of the Robin Laplacian.

The main purpose of the current work is two-fold. Firstly, we
present a novel finite-dimensional orthogonality relation for Macdonald's spherical functions at a positive integral level $c$, which gives rise to an explicit discrete Fourier transform.
Secondly, we show---by means of a continuum limit as $c\to\infty$---that this orthogonality relation entails the orthogonality of the eigenfunctions of the repulsive Robin Laplacian together with the explicit formula for their quadratic norms.

Both results are uniform: they hold for every reduced irreducible affine root system $R$ not of type $A^{(2)}_{2n}$, the exceptional types included. Previously, orthogonality and norm formulas were available only in special cases: case by case for the classical types for the orthogonality, and in type $\tilde{A}_n$ and small rank for the norms (cf. Remark \ref{lieb:rem}). Proving the orthogonality relation directly at finite level allows us to bypass the need to control possible degeneracies in the spectrum altogether. The affine orthogonality relation is proved by pulling back a Poisson summation formula along the Bethe map, which rewrites the discrete sum over the nodes as a series of twisted constant terms. A Voronoi-type bound shows that only finitely many of these survive, and their total is identified with the Poincar\'e series of the affine stabilizer by means of the Kilmoyer--Solomon double coset decomposition (Section \ref{sec4}). For $t=0$ the discrete Fourier transform reduces to discrete Fourier transforms for Weyl characters at elements of finite order of the corresponding compact simple Lie group: in the case that the affine Lie algebra associated with $R$ is untwisted, the underlying orthogonality relation amounts to the unitarity of the Kac--Peterson modular $S$-matrix \cite[\S 13.8]{kac:infinite-dimensional}, \cite[Section 4]{die:affine} (cf. also \cite{hri-wal:weight-lattice}), and in the twisted case to \cite[Proposition 5.4]{hri-pat:discretization} (cf. Remark \ref{t0-limit:rmk}). Our results thus provide a $t$-deformation of these classical orthogonality relations and discrete Fourier transforms.

The Macdonald spherical functions were introduced in \cite{mac:spherical-functions} and developed in
 \cite{mac:spherical} within the context of the zonal spherical functions on a group of $p$-adic type: under the Satake isomorphism they correspond (up to normalization) to the standard basis of the spherical Hecke algebra (cf. \cite{nel-ram:kostka} for a comprehensive overview of their algebraic and combinatorial properties).
An elementary proof of their orthogonality relations, which bypasses the underlying group structure, was provided by Macdonald in \cite[\S 10]{mac:orthogonal}.
In \cite{die-ems:discrete} it was shown that the Macdonald spherical functions restricted to the dominant weights in a dilated Weyl alcove at level $c$ diagonalize a lattice discretization of the Robin Laplacian on the Weyl alcove (cf. also \cite{die:affine} for further properties of these periodic Macdonald spherical functions).
The finite-dimensional orthogonality relation presented here constitutes an affine analog of Macdonald's orthogonality relation for these periodic Macdonald spherical functions, and the continuum limit rests on the convergence of the lattice Robin Laplacian to its continuous counterpart.

The plan of presentation reads as follows.

Section \ref{sec2} presents the Plancherel formula for the repulsive Robin Laplacian on the Weyl alcove; its proof hinges on the results of Sections \ref{sec3}--\ref{sec5}.

Section \ref{sec3} presents the discrete Fourier transform for Macdonald spherical functions.

Section \ref{sec4}  proves the affine analog of Macdonald's orthogonality relation for the Macdonald spherical functions that underlies the discrete Fourier transform.

Section \ref{sec5} derives the orthogonality relation for the eigenfunctions of the repulsive Robin Laplacian from the affine orthogonality relation for the Macdonald spherical functions in Section \ref{sec3} by means of a continuum limit.

\begin{remark}\label{lieb:rem}
For  the affine permutation group in arbitrary dimension (i.e. for the affine Weyl group of type $\tilde{A}_n$), the Helmholtz equation with Robin boundary conditions inside the Weyl alcove turns out to be closely related to the spectral problem for a quantum-mechanical many-body system introduced by Lieb and Liniger \cite{lie-lin:exact}. The particle system in question models  the dynamics of bosons on the circle in the presence of pairwise zero-range interactions, also known as `delta potentials'. Indeed, when restricting the explicit Bethe Ansatz solution  of the spectral problem for the repulsive Lieb--Liniger model \cite{dor:orthogonality,gau:bethe,kor-bog-ize:quantum,lie-lin:exact,yan-yan:thermodynamics}  to the center-of-mass frame,
one arrives at a corresponding solution given by a suitable combination of plane waves for the spectral problem of the repulsive Robin Laplacian in the Weyl alcove associated with the affine permutation group \cite{die:diagonalization}.  In the limits of weak coupling or strong coupling the Lieb--Liniger model degenerates  to a system of free bosons or free fermions on the circle \cite{gir:relationship}, the spectral theory of which is governed by  the  Helmholtz equation with Neumann or Dirichlet boundary conditions, respectively.
The Lieb--Liniger model of integrable bosons  with zero-range interactions on the circle and its Bethe Ansatz solutions admit a generalization in terms of an arbitrary affine Weyl group
\cite{ems-opd-sto:periodic} (cf. also \cite{gau:bethe,gut:integrable,gut-sut:completely,hec:yang} for the case of finite Coxeter groups, which in the crystallographic case correspond rather
to the Robin Laplacian on an unbounded Weyl chamber \cite{die:plancherel}).
For instance, the affine Weyl groups of rank two correspond to Robin Laplacians on the Euclidean M\"obius triangles, i.e. on
the equilateral triangle (type $\tilde{A}_2$), on the isosceles right triangle (type $\tilde{B}_2=\tilde{C}_2$), or on the half equilateral triangle (type $\tilde{G}_2$), respectively (cf. \cite{bus-die-maz:norm} where the corresponding norm formulas were verified for such small examples). The orthogonality of the eigenfunctions for the Robin Laplacian on the Weyl alcove was verified in this context on a case-by-case basis for affine Weyl groups of classical type (i.e. types $\tilde{A}_n$, $\tilde{B}_n$, $\tilde{C}_n$, and $\tilde{D}_n$) within the framework of the (algebraic) Bethe Ansatz formalism
\cite{die:diagonalization,die-ems:orthogonality,dor:orthogonality}, while in type $\tilde{A}_n$
the quadratic norm formula reduces to the celebrated Gaudin--Korepin formula  \cite{gau:bethe,kor:calculation} (cf. \cite[Section 6.3]{ems:affine}).
Notice that Macdonald's spherical functions amount to Hall--Littlewood polynomials in type $\tilde{A}_n$.
From this perspective, our approach below extends---beyond type $\tilde{A}_n$---a recent proof in \cite{die:gaudin} of the affine counterpart of Macdonald's orthogonality relation for the Hall--Littlewood polynomials, whose explicit Gaudin-type finite-level corrections to the orthogonality weights had been conjectured previously in \cite{die:finite-dimensional}.
\end{remark}

\section{Plancherel formula for the repulsive Robin Laplacian}\label{sec2}

Let $R_0\subset V$ denote a reduced
crystallographic root system spanning a
 real finite-dimensional Euclidean vector space $V$ with
inner product $\langle \cdot , \cdot \rangle$ and norm $|x|:=\langle x,x\rangle^{1/2}$ (cf. \cite{bou:groupes} for further background regarding root systems). Unless explicitly stated otherwise, it will be assumed  that $R_0$ is irreducible. We fix a choice of positive roots $R_0^+$ (and put $R_0^-:=-R_0^+$) with simple roots $\alpha_1,\ldots,\alpha_n$ ($n:=\dim(V)$), and we write $x^\vee:=2x/\langle x,x\rangle$ for $x\in V\setminus\{0\}$; in particular, $\alpha^\vee$ is the coroot associated with $\alpha\in R_0$, and $R_0^\vee:=\{\alpha^\vee\mid\alpha\in R_0\}$ denotes the dual root system (with positive roots $\alpha^\vee$, $\alpha\in R_0^+$). Let
\begin{subequations}\label{root-notation}
\begin{align}
Q&=Q(R_0):=\operatorname{Span}_{\mathbb{Z}}\{\alpha\mid\alpha\in R_0\},\label{Q}\\
P&=P(R_0):=\{\lambda\in V\mid\langle\lambda,\alpha^\vee\rangle\in\mathbb{Z},\ \forall\alpha\in R_0\},\label{P}\\
P^+&=P^+(R_0):=\{\lambda\in V\mid\langle\lambda,\alpha^\vee\rangle\in\mathbb{Z}_{\geq0},\ \forall\alpha\in R_0^+\},\label{d-cone}\\
A&=A(R_0):=\{x\in V\mid 0<\langle x,\alpha\rangle<1,\ \forall\alpha\in R_0^+\},\label{Ad}
\end{align}
\end{subequations}
denote the root lattice, the weight lattice, the cone of dominant weights, and the Weyl alcove of $R_0$, respectively, and let
\begin{equation}\label{rho}
\rho(R_0):=\frac12\sum_{\alpha\in R_0^+}\alpha.
\end{equation}
A vector $x\in V$ is called \emph{dominant} if $\langle x,\alpha\rangle\geq0$ for all $\alpha\in R_0^+$. For root systems $R\subset V$ whose roots are positive multiples of those of $R_0$ (such as $R_0^\vee$), the corresponding objects $Q(R)$, $P(R)$, $P^+(R)$, $A(R)$ and $\rho(R)$ are defined by the same formulas with $R_0$ replaced by $R$ (and $R_0^+$ replaced by the corresponding positive multiples of the positive roots of $R_0$). In particular, we abbreviate $Q^\vee:=Q(R_0^\vee)$, $P^\vee:=P(R_0^\vee)$, $P^{\vee,+}:=P^+(R_0^\vee)$ and $A^\vee:=A(R_0^\vee)$.

\subsection{Robin problem on the Weyl alcove}
We will consider the Helmholtz equation
\begin{equation}\label{helmholtz}
(\nabla^2 +E )\psi = 0
\end{equation}
for functions $\psi:\bar{A}\to \mathbb{C}$ that are smooth on the closure $\bar{A}$ of the Weyl alcove $A$ \eqref{Ad}, where $\nabla^2$ and $E$ denote the Laplacian on $V$ and the spectral parameter.

The Weyl alcove $A$ \eqref{Ad} is bounded by walls stemming from the highest root $\varphi$ of $R_0$ and the simple roots $\alpha_1,\ldots,\alpha_n$:
\begin{equation}\label{walls}
V_j:=\{ x\in V \mid \langle x,\alpha_j \rangle +\delta_{j,0} =0 \} \quad\text{for} \ j=0,\ldots ,n.
\end{equation}
Here $\delta_{j,0}$ denotes the Kronecker delta and $\alpha_0:=-\varphi$. Notice that $\alpha_j^\vee$ is an inward-pointing normal of $A$ at the wall $V_j$ ($j=0,\ldots ,n$).
At these walls  the Helmholtz equation \eqref{helmholtz} will be endowed with Robin boundary conditions of the form
\begin{equation}\label{robin}
\bigl( \langle \nabla \psi
,\alpha_j^\vee \rangle - g_{\alpha_j}\psi
\bigr)
|_{x\to V_j}=0 ,
\quad j=0,\ldots ,n,
\end{equation}
where $\nabla $ stands for the gradient and  $g_{\alpha}$,
$\alpha\in R_0$ denote real parameters
such that $g_{\alpha}=g_{\beta}$ if
$\langle \alpha,\alpha\rangle=\langle \beta ,\beta\rangle$. Throughout it will be assumed that our Robin boundary conditions are \emph{repulsive}, i.e. $\boxed{g_\alpha >0}$.

\subsection{Bethe Ansatz wave function}
For a wave vector  $\xi$ in the Weyl chamber
\begin{equation}\label{C}
C  :=\{\xi \in V \mid \langle
\xi,\alpha \rangle >0,\ \forall
\alpha \in R_0^+ \} ,
\end{equation}
let us define the Bethe Ansatz wave function on $A$ \eqref{Ad} via the plane-wave expansion
\begin{equation}\label{BAWF}
\psi_\xi(x):=\sum_{w\in W_0}\mathcal{C}(w\xi)e^{\mathrm{i}\langle w\xi,x\rangle}\quad \text{with}\quad
\mathcal{C}(\xi):=\prod_{\alpha\in R_0^+}\frac{\langle\xi,\alpha^\vee\rangle-\mathrm{i}g_\alpha}{\langle\xi,\alpha^\vee\rangle} ,
\end{equation}
where the sum is over the Weyl group $W_0$ of $R_0$ generated by the orthogonal reflections in the hyperplanes $V_1,\ldots, V_n$ \eqref{walls} bounding $C$ \eqref{C}.

The following proposition can be gleaned from \cite[Theorem 2.6]{ems-opd-sto:periodic}; in essentially the present form the statement can be retrieved from  \cite[Section 2]{bus-die-maz:norm} together with a short elementary proof.

\begin{proposition}[\cite{bus-die-maz:norm,ems-opd-sto:periodic}]\label{BA:prp}
The Bethe Ansatz wave function $\psi_\xi (x)$  \eqref{BAWF}
solves the Helmholtz equation \eqref{helmholtz} on $A$ \eqref{Ad}, with Robin boundary conditions  of the form in \eqref{robin} and eigenvalue $E=\langle \xi ,\xi\rangle$:
\begin{subequations}
\begin{equation}\label{eigen}
- \nabla^2\psi_{\xi}= \langle\xi,\xi  \rangle \psi_{\xi},
\end{equation}
provided the wave vector $\xi \in C$ \eqref{C} satisfies the following algebraic system of Bethe Ansatz equations:
\begin{equation}\label{BAE}
e^{\mathrm{i}\langle \xi ,\alpha_j^\vee \rangle}= 
\prod_{ \alpha\in R_0^+}
\left( \frac{\langle\xi,\alpha^\vee \rangle+\mathrm{i}g_{\alpha}}
{\langle\xi,\alpha^\vee \rangle-\mathrm{i}g_{\alpha}} \right)^{\langle \alpha_j^\vee,\alpha\rangle}
\quad\text{for}\ j=1,\ldots, n.
\end{equation}
\end{subequations}
\end{proposition}

\subsection{Orthogonality relation}

Upon solving the Bethe Ansatz equations \eqref{BAE}, Proposition \ref{BA:prp} provides solutions for the Helmholtz equation \eqref{helmholtz}.
Following ideas going back to Yang and Yang \cite{yan-yan:thermodynamics}, the required
solutions for the Bethe Ansatz equations were constructed
in terms of the global minima of a family of  Morse functions associated with the dominant weights
of $R_0$  \cite[Sections 2 and 9]{ems-opd-sto:periodic}.
Specifically, for any $\mu\in P^{+}$ the unique
global minimum $\xi_{\mu}$ of the radially unbounded strictly convex Morse function
\begin{equation}\label{mf}
U_{\mu} (\xi ):= \frac{1}{2}\langle
\xi,\xi\rangle
+\sum_{\alpha\in R_0^+}
\langle \alpha,\alpha \rangle\int_0^{\langle
\xi,\alpha^\vee\rangle}\arctan\left(\frac{s}{g_{\alpha}}\right)\text{d}s
-2\pi \langle
\rho(R_0)+\mu,\xi\rangle ,
\end{equation}
provides a solution to the Bethe Ansatz equations \eqref{BAE}.
Indeed, by means of the identity $e^{2\mathrm{i}\arctan s}= \frac{1+\mathrm{i}s}{1-\mathrm{i}s}$ the equation $\nabla U_\mu  (\xi)=0$ for the critical point  of the Morse function,
\begin{equation}\label{critical}
\xi +2 \sum_{\alpha\in R^+_0} \arctan\left(\frac{\langle
\xi,\alpha^\vee\rangle}{g_{\alpha}}\right) \alpha = 2\pi \bigl(\rho(R_0)+\mu\bigr)  ,
\end{equation}
is seen to coincide with the Bethe Ansatz equation after
multiplication by $\mathrm{i}$, pairing with $\alpha_j^\vee$, and exponentiation (cf.  \cite[Proposition 2.9]{ems-opd-sto:periodic}).  It moreover follows from Eq. \eqref{critical} that $\xi_\mu\in C$ \eqref{C}  (cf.  \cite[Proposition 2.10]{ems-opd-sto:periodic}).

The first main result  of the present work establishes that the corresponding solutions $ \psi_{\xi_\mu}(x) $, $\mu\in P^{+}$ of the Helmholtz equation form an orthogonal system on $A$ with respect to the Lebesgue measure $\text{d}x$ on $V$. Its proof  is relegated to Section \ref{sec5}.
\begin{theorem}[Orthogonality Relation]\label{orthogonality:thm}
For any $\mu,\nu\in P^{+}$ one has that
\begin{subequations}
\begin{equation}\label{orthogonality}
\boxed{\frac{1}{|W_0|\,\operatorname{Vol}(A)}\int_{A} \psi_{\xi_\mu}(x) \overline{\psi_{\xi_\nu}(x)}\, \text{d}x=
\begin{cases}
0 & \text{if}\ \mu\neq\nu ,\\[1ex]
\mathcal{N}_\infty(\xi_\mu) & \text{if}\ \mu=\nu ,
\end{cases}}
\end{equation}
where $\operatorname{Vol}(A):=\int_{A}\text{d}x$ (so $|W_0|\operatorname{Vol}(A)=\operatorname{Vol}(V/Q^\vee)$) and
\begin{equation}\label{norm}
 \mathcal{N}_\infty(\xi):=\mathcal{C}(\xi)\mathcal{C}(-\xi)\det H(\xi) .
\end{equation}
Here $H(\xi):V\to V$ denotes the (positive definite) Hessian of the Morse function
$U_\mu(\xi)$ \eqref{mf}:
\begin{equation}\label{hessian}
H(\xi)\eta = \eta + \sum_{\alpha\in R_0^+}
\frac{ 2g_\alpha \langle \eta,\alpha^\vee\rangle }
{g_\alpha^2+\langle \xi,\alpha^\vee\rangle^2}\,\alpha \qquad (\eta\in V),
\end{equation}
\end{subequations}
i.e. $\langle H(\xi)\zeta,\eta\rangle=\partial_\zeta\partial_\eta U_\mu(\xi)$
(which does not depend on $\mu$).
\end{theorem}

\begin{remark}
For a classical root system $R_0$, the orthogonality part of Theorem \ref{orthogonality:thm} (i.e. without the norm formula) follows on a case-by-case basis from
 \cite[Theorem 5.1]{dor:orthogonality}  and \cite[Theorem 6.3]{die:diagonalization} if  $R_0=A_n$,  and from \cite[Theorems 13.1 and 13.2]{die-ems:orthogonality} if  $R_0=B_n, C_n$ or $D_n$.
For general $R_0$, the orthogonality together with the explicit expression for the quadratic norm in terms of
$\mathcal{N}_\infty(\xi)$ \eqref{norm}---which extrapolates the Gaudin--Korepin formula pertaining to the case $R_0=A_n$ \cite{kor:calculation}---was conjectured by the second named
author in \cite[Conjecture 6.2.4]{ems:affine}, cf. also \cite[Equation (11)]{ems:completeness} (in these references the Bethe Ansatz wave function is normalized with an extra factor $|W_0|^{-1}$). The conjectured norm formula was validated for root systems of rank $\leq 3$ by means of symbolic computer algebra in  \cite{bus-die-maz:norm}.
\end{remark}

\begin{remark}\label{bounds:rmk}
By \cite[Proposition 2.10]{ems-opd-sto:periodic}, the solution $\xi_\mu$ of the Bethe Ansatz equations \eqref{BAE} associated with $\mu\in P^{+}$ belongs to the dominant Weyl chamber $C$ \eqref{C} and satisfies the bounds
\begin{subequations}
\begin{equation}\label{bounds}
\frac{2\pi\langle \rho(R_0)+\mu,\alpha^\vee\rangle}{1+K (g)}\leq \langle \xi_\mu,\alpha^\vee\rangle\leq 2\pi \langle \rho(R_0)+\mu,\alpha^\vee\rangle ,\qquad \forall\alpha\in R_0^+ ,
\end{equation}
where
\begin{equation}\label{bounds-K}
K (g):=\frac{4}{n}\sum_{\alpha\in R_0^+} \frac{1}{g_\alpha} .
\end{equation}
\end{subequations}
In the present work these bounds will not be needed.
\end{remark}

\subsection{Plancherel formula}
The completeness of the orthogonal system $ \psi_{\xi_\mu}$, $ \mu\in P^{+}$ in the Hilbert space $L^2(A,\text{d}x)$ was established in \cite[Theorem 1]{ems:completeness}. Together with Theorem \ref{orthogonality:thm} this implies that $-\nabla^2$ with domain $\mathcal{D}:=\text{Span}_\mathbb{C}\{ \psi_{\xi_\mu}\mid \mu\in P^{+}\}$ is essentially self-adjoint in $L^2(A,\text{d}x)$, since it possesses a complete orthogonal system of eigenfunctions with real eigenvalues. By Green's identity, $-\nabla^2$ is moreover symmetric on the larger domain of smooth functions on $\bar{A}$ satisfying the boundary conditions \eqref{robin}, so its closure on this larger domain coincides with its closure on $\mathcal{D}$. We denote this self-adjoint closure by $-\nabla^2_g$ and refer to it as the \emph{repulsive Robin Laplacian} on $A$; it coincides with the positive self-adjoint operator associated with the Robin problem by means of its quadratic form in \cite[Proposition 9]{ems:completeness}, since by \cite[Proposition 9(iv)]{ems:completeness} the latter is a self-adjoint extension of the former. We thus arrive at the following Plancherel formula for the repulsive Robin Laplacian on the Weyl alcove in terms of the weight function
\begin{equation}\label{weight-infty}
\Delta_\infty(\xi):=\mathcal{N}_\infty(\xi)^{-1}
\end{equation}
(the subscript $\infty$ anticipates that $\mathcal{N}_\infty$ and $\Delta_\infty$ arise in Section \ref{sec5} as limits for $c\to\infty$ of their counterparts $\mathcal{N}_c$ and $\Delta_c$ at level $c$ from Section \ref{sec3}, cf. Lemma \ref{norms-limit:lem}).

\begin{corollary}[Plancherel Formula for the Repulsive Robin Laplacian]\label{plancherel:cor}
The Bethe Ansatz wave functions $\psi_{\xi_\mu}$, $\mu\in P^{+}$, form an orthogonal basis of
$L^2(A,\text{d}x)$ consisting of eigenfunctions of the repulsive Robin Laplacian $-\nabla^2_g$:
\begin{subequations}
\begin{equation}\label{eigenvalue}
\forall\mu\in P^{+}:\quad -\nabla^2_g\psi_{\xi_\mu}= \langle\xi_\mu,\xi_\mu  \rangle \psi_{\xi_\mu}.
\end{equation}
Specifically, for any $f\in L^2(A,\text{d}x)$ one has that
\begin{equation}\label{inversion}
\begin{gathered}
f=\frac{1}{|W_0|\,\operatorname{Vol}(A)}\sum_{\mu\in P^{+}} \hat{f}(\mu)\,\psi_{\xi_\mu}\,\Delta_\infty(\xi_\mu) \\
\text{with}\quad
\hat{f}(\mu)= (\mathcal F_\infty f)(\mu):=\int_{A} f(x)\overline{\psi_{\xi_\mu}(x)}\,\text{d}x ,
\end{gathered}
\end{equation}
where the series converges in $L^2(A,\text{d}x)$, and the Parseval identity 
\begin{equation}\label{parseval}
\int_{A} |f(x)|^2\,\text{d}x=\frac{1}{|W_0|\,\operatorname{Vol}(A)}\sum_{\mu\in P^{+}} |\hat{f}(\mu)|^2\,\Delta_\infty(\xi_\mu) 
\end{equation}
is satisfied.
\end{subequations}
\end{corollary}

In other words, the map $f\mapsto \hat f=\mathcal{F}_\infty f$ in Corollary \ref{plancherel:cor} is a unitary isomorphism from $L^2(A,\text{d}x)$ onto
$\ell^2\bigl(P^{+}, \frac{\Delta_\infty(\xi_\mu)}{|W_0|\operatorname{Vol}(A)}\bigr)$ that diagonalizes the repulsive Robin Laplacian: 
\begin{subequations}
\begin{equation}\label{diagonalization}
\widehat{(-\nabla^2_g f)}(\mu)=\langle\xi_\mu,\xi_\mu\rangle\hat f(\mu)
\end{equation}
for $f$ in the domain of $-\nabla^2_g$, which is given by
\begin{equation}\label{spectral}
 \Bigl\{ f\in L^2(A,\text{d}x)\ \Big|\ \sum_{\mu\in P^{+}} \langle\xi_\mu,\xi_\mu\rangle^2\,|\hat{f}(\mu)|^2\,\Delta_\infty(\xi_\mu)<\infty\Bigr\} .
\end{equation}
\end{subequations}

\section{A discrete Fourier transform for Macdonald spherical functions}\label{sec3}

Throughout this section $c$ denotes a positive integer, which will play the role of the scaling parameter of the affine root system and of the level (cf. Remark \ref{kac:rem}). While the affine root system, the nodes and the weights below make sense for any real $c>0$, the integrality of $c$ guarantees that the affine Weyl group preserves the weight lattice (so that the labels of the Macdonald spherical functions can be taken from a fundamental domain, cf. \eqref{Pc}); it is moreover essential for the Poisson summation formula underlying the proof of the affine orthogonality relation in Section \ref{sec4.2}.

\subsection{Affine root system and Weyl group}\label{sec3.1}
\emph{Admissible pair}. Let $\vartheta$ denote the highest short root of $R_0$ (recall that $\varphi$ is the highest root, so $\vartheta=\varphi$ if $R_0$ is simply laced).
We fix a second root system $\hat{R}_0\subset V$ of the form
\begin{equation}\label{admissible}
\hat{R}_0=R_0^\vee\qquad\text{or}\qquad \hat{R}_0=u_\varphi R_0\ \ \text{with}\ u_\varphi:=\frac{2}{\langle\varphi,\varphi\rangle},
\end{equation}
so that $(R_0,\hat{R}_0)$ is an \emph{admissible pair} in the sense of \cite[\S 1]{mac:orthogonal}.
For $\alpha\in R_0$ we write $\hat\alpha\in\hat R_0$ for the root positively proportional to $\alpha$, i.e.
\begin{equation}
\hat\alpha:=
\begin{cases}
\alpha^\vee&\text{if}\ \hat R_0=R_0^\vee\\
u_\varphi\alpha&\text{if}\ \hat R_0=u_\varphi R_0
\end{cases}
\end{equation}
(so for $R_0$ simply laced both cases coincide).
Hence $\alpha^\vee = m_\alpha \hat\alpha$ with
$m_\alpha=2\langle\alpha ,\hat \alpha\rangle^{-1}$, i.e.
$m_\alpha=1$ if $\hat R_0=R_0^\vee$ and $m_\alpha= \tfrac{\langle\varphi,\varphi\rangle}{\langle\alpha,\alpha\rangle}$ if $\hat R_0=u_\varphi R_0$, which implies
that $m_\alpha\in \{1,m_\vartheta\}\subset \{ 1,2,3\}$.

\emph{Affine root system}. 
The admissible pair $(R_0,\hat R_0)$ determines the reduced irreducible affine root system (cf. \cite[\S 1.4]{mac:affine})
\begin{equation}\label{R}
R:=\{ \alpha^\vee +m_\alpha rc\mid \alpha\in R_0,\ r\in\mathbb{Z}\},
\end{equation}
where the affine root $ \alpha^\vee +m_\alpha rc=m_\alpha(\hat\alpha+rc)$ is viewed as the affine linear function $x\mapsto m_\alpha(\langle x,\hat\alpha\rangle +rc)$ on $V$.
Notice that $R=R_0^\vee+\mathbb{Z}c$ if $\hat R_0=R_0^\vee$ (so in particular when $R_0$ is simply laced).
Finally, we write 
\begin{equation}\label{theta}
\theta :=
\begin{cases}
\vartheta&\text{if}\ \hat R_0=R_0^\vee\\
\varphi &\text{if}\ \hat R_0=u_\varphi R_0
\end{cases} ,
\end{equation}
so that $\hat\theta=\theta^\vee$ is the highest root of $\hat R_0$. The simple roots of $R$ then read
\begin{equation}\label{simple-base}
a_j:= \alpha_j^\vee+ c\, \delta_{j,0},\quad j=0,1,\ldots,n,
\end{equation}
where $\alpha_0:=-\theta$ (for the admissible pair $(R_0^\vee,R_0)$ of Section \ref{sec5} this becomes $\alpha_0=-\varphi^\vee$, in accordance with \eqref{walls}).

\emph{Lattices}.
Besides the lattices $Q$, $P$, $Q^\vee$ and $P^\vee$ of Section \ref{sec2}, we will use $\hat P:=P(\hat R_0)$, $\hat Q^\vee:=Q(\hat R_0^\vee)$ and $\hat P^\vee:=P(\hat R_0^\vee)$ (cf. \eqref{root-notation}).
 Since $\hat\alpha^\vee=m_\alpha\alpha$ with $m_\alpha\in\mathbb{Z}_{>0}$, one has
 \begin{equation}
 \hat Q^\vee\subset Q\subset P, 
 \end{equation}
and we put
\begin{equation}\label{index}
\operatorname{Ind}(R_0,\hat R_0):=|P/\hat Q^\vee| 
\end{equation}
(so if $\hat R_0=R_0^\vee$ then $\hat P=P^\vee$, $\hat Q^\vee=Q$ and $\operatorname{Ind}(R_0,R_0^\vee)=|P/Q|$).

\emph{Affine Weyl group}.
The affine Weyl group $W$ of $R$ is the group generated by the orthogonal reflections in the affine hyperplanes $\langle x,\hat\alpha\rangle=rc$ ($\alpha\in R_0^+$, $r\in\mathbb{Z}$); one has $W=W_0\ltimes \tau(c\hat Q^\vee)$, where $\tau_y(x):=x+y$. A fundamental domain for the action of $W$ on $V$ is given by the closed alcove
\begin{align}\label{Ac}
A_c&:=\{x\in V\mid  a_j(x)\geq 0\ (j=0,\ldots,n)\}\\
&=\{x\in V\mid \langle x,\alpha_j\rangle\geq 0\ (j=1,\ldots,n),\ \langle x,\hat\theta\rangle\leq c\} \nonumber \\
&=\{x\in V\mid 0\leq\langle x,\hat\alpha\rangle\leq c,\ \forall\alpha\in R_0^+\}=c\bar A(\hat{R}_0). \nonumber
\end{align}
Since $c\hat Q^\vee\subset P$, the group $W$ acts on $P$ and
\begin{equation}\label{Pc}
P_c:=P\cap A_c=\{\lambda \in P \mid 0\leq\langle \lambda,\hat\alpha\rangle\leq c,\ \forall\alpha\in R_0^+\} 
\end{equation}
is a fundamental domain for this action. The spectral labels will be taken from the finite set
\begin{equation}\label{hPc}
\hat P_c:=\hat{P}\cap c \bar{A}(R_0)=\{\mu\in\hat P\mid 0\leq \langle\mu,\alpha\rangle\leq c,\ \forall\alpha\in R_0^+\}.
\end{equation}
The group $W$ acts on the affine root system $R$ via $(wa)(x):=a(w^{-1}x)$, and we denote by
\begin{equation}\label{Rplus}
R^+:=\{ \alpha^\vee+m_\alpha rc\mid \alpha\in R_0,\ r>0\}\cup\{ \alpha^\vee \mid\alpha\in R_0^+\}
\end{equation}
the set of positive affine roots for the simple basis \eqref{simple-base}, i.e. the set of affine roots $m_\alpha(\hat\alpha+rc)$ that are positive on the interior of $A_c$.

\emph{Multiplicative length function}.
Let $t_\alpha$, $\alpha\in R_0$ denote real parameters such that $t_\alpha\in(-1,1)\setminus\{0\}$ (the value $t_\alpha=0$ can be included by continuity in the final formulas, cf. Remark \ref{t0-limit:rmk}) and $t_\alpha=t_\beta$ if $\langle\alpha,\alpha\rangle=\langle\beta,\beta\rangle$, and put $t_a:=t_\alpha$ for $a=m_\alpha(\hat\alpha+rc)\in R$. For $w\in W$ we define the multiplicative length function
\begin{equation}\label{tw}
t_w:=\prod_{a\in R(w)}t_a \quad\text{with}\quad R(w):=R^+\cap w^{-1}R^-\ \text{and}\ R^-:=-R^+ ,
\end{equation}
so that the length $\ell(w):=|R(w)|$ counts the affine hyperplanes $\langle x,\hat\alpha\rangle=rc$ ($\alpha\in R_0^+$, $r\in\mathbb{Z}$) separating the interiors of $A_c$ and $w^{-1}A_c$, and $t_w$ attaches the weight $t_\alpha$ to each such hyperplane. Since $a\mapsto -wa$ maps $R(w)$ bijectively onto $R(w^{-1})$, one has $\ell(w)=\ell(w^{-1})$ and $t_w=t_{w^{-1}}$, so the hyperplanes separating $A_c$ and $wA_c$ may be counted equally well. For $\lambda\in P_c$ the stabilizer
\begin{equation}
W_\lambda:=\{w\in W\mid w\lambda=\lambda\}
\end{equation}
is a finite parabolic subgroup of $W$, and we define its (generalized) Poincar\'e series
\begin{equation}\label{poincare}
W_\lambda(t):=\sum_{w\in W_\lambda}t_w .
\end{equation}
Similarly, $W_{0,\lambda}(t):=\sum_{w\in W_{0,\lambda}}t_w$ with $W_{0,\lambda}:=W_\lambda\cap W_0$.

\begin{remark}\label{poincare:rmk}
The linear parts of the reflections in $W_\lambda$ generate the Weyl group of the finite root subsystem $R_\lambda:=\{\alpha\in R_0\mid \langle\lambda,\hat\alpha\rangle\in c\mathbb{Z}\}$ of $R_0$, and $w\mapsto w'$ (with $w'$ denoting the linear part of $w$) identifies $W_\lambda$ with this Weyl group in a length-preserving way, with respect to the positive system of $R_\lambda$ determined by the gradients of the simple affine roots vanishing at $\lambda$. Since the Poincar\'e series does not depend on the choice of positive system (two positive systems of $R_\lambda$ being conjugate under its Weyl group, with respect to which $t$ is invariant), Macdonald's product formula for the Poincar\'e series of Weyl groups with multiplicative length functions \cite{mac:poincare} (cf. also \cite[\S 10]{mac:orthogonal}) can be formulated as follows. For a $W_0$-orbit $O\subset R_0$ we write $t_O$ for the common value of $t_\beta$ ($\beta\in O$). For a root subsystem $S\subseteq R_0$ with positive roots $S^+:=S\cap R_0^+$, let $\rho_O(S):=\frac12\sum_{\beta\in S^+\cap O}\beta$ and
\begin{equation}\label{t-rho}
t^{\langle\rho(S),\alpha^\vee\rangle}:=\prod_{O\in R_0/W_0}t_O^{\langle\rho_O(S),\alpha^\vee\rangle}\qquad(\alpha\in S),
\end{equation}
where the exponents $\langle\rho_O(S),\alpha^\vee\rangle$ are nonnegative integers for $\alpha\in S^+$. Then
\begin{equation}\label{poincare-product}
W_\lambda(t)=\prod_{\alpha\in R_\lambda^+}
\frac{1-t_\alpha\, t^{\langle\rho(R_\lambda),\alpha^\vee\rangle}}{1-t^{\langle\rho(R_\lambda),\alpha^\vee\rangle}}
\qquad\text{with}\quad R_\lambda^+:=R_\lambda\cap R_0^+ ;
\end{equation}
in particular, $W_\lambda(t)>0$ as each factor is positive for $|t_\alpha|<1$.
For $W_{0,\lambda}$ the same formula holds with $R_\lambda$ replaced by the parabolic subsystem $R_{0,\lambda}:=\{\alpha\in R_0\mid\langle\lambda,\alpha\rangle=0\}$, cf. Eq. \eqref{W0-product} below.
In the present work the product formula \eqref{poincare-product} yields the quadratic norm on the right-hand side in Theorem \ref{finite-orthogonality:thm} explicitly in terms of the root data.
There $\lambda\in P_c\subset A_c$, so $R_\lambda^+=\{\alpha\in R_0^+\mid\langle\lambda,\hat\alpha\rangle\in\{0, c\}\}$.
\end{remark}

\begin{remark}\label{kac:rem}
The affine Lie algebra $\hat{\mathfrak g}$ associated with the admissible pair $(R_0,\hat R_0)$ is the one whose system of real roots is (a rescaled copy of) the dual affine root system $R^\vee=\{2a/\langle a',a'\rangle\mid a\in R\}$ (with $a'$ denoting the gradient of $a$), viewed as affine functions on the hyperplane on which the null root $\delta$ takes the value $c$ (i.e. at level $c$), cf. \cite[Remark 4.3]{die:affine}; its finite root system is thus of the type of $R_0$. Specifically, if $\hat R_0=u_\varphi R_0$ then $\hat{\mathfrak g}$ is the untwisted affine Lie algebra $X_N^{(1)}$ with $X_N$ the type of $R_0$, whereas if $\hat R_0=R_0^\vee$ with $R_0$ not simply laced then $\hat{\mathfrak g}$ is of twisted type $D^{(2)}_{n+1}$, $A^{(2)}_{2n-1}$, $E^{(2)}_6$, or $D^{(3)}_4$ for $R_0$ of type $B_n$, $C_n$, $F_4$, or $G_2$, respectively (cf. Tables Aff 1--3 in \cite[\S 4.8]{kac:infinite-dimensional}). This exhausts the affine Lie algebras not of type $A^{(2)}_{2n}$. (In the terminology of \cite{mac:affine}, $R$ itself is of the form $S(R_0^\vee)$ if $\hat R_0=R_0^\vee$ and of the form $S(R_0)^\vee$ if $\hat R_0=u_\varphi R_0$; to avoid confusion we will refer to the two cases in \eqref{admissible} only through $\hat R_0$ or through $\hat{\mathfrak g}$.)
Notice that no normalization of the root lengths is imposed here: a rescaling of $\langle\cdot,\cdot\rangle$ by a positive factor $s$ leaves $P$, $Q$, $\hat Q^\vee$, $A_c$ and $W$ unchanged and rescales the spectral side ($\hat P$ and the nodes $\xi^{(c)}_\mu$ below) by $1/s$, so that the pairing $\langle \xi,x\rangle$ between spectral and position variables is preserved; all formulas below are compatible with this rescaling, so the only genuine scale in the problem is the level $c$.
\end{remark}

\subsection{Macdonald spherical functions}\label{sec3.2}
 Macdonald spherical functions first arose in the context of the harmonic analysis on Lie groups of $p$-adic type \cite{mac:spherical} as  functions
on the cone of dominant weights $P^+$ \eqref{d-cone}. For a wave vector $\xi\in 2\pi A$, with $A$ the Weyl alcove \eqref{Ad} of $R_0$, the value of the Macdonald spherical function at  $\lambda\in P^+$ is given explicitly  by
\begin{equation}\label{msf-decomposition}
  M_\lambda(\xi )
  =\sum_{w\in W_0} C(w\xi) e^{\mathrm{i}\langle w\xi,\lambda\rangle} \quad\text{with}\ C(\xi):= \prod_{\alpha\in R_0^+} 
   \frac{ 1-t_{\alpha} e^{-\mathrm{i}\langle  \xi,\alpha\rangle}}  { 1-e^{-\mathrm{i}\langle  \xi,\alpha\rangle}},
 \end{equation}
where $t_\alpha$, $\alpha\in R_0$ are the parameters from Section \ref{sec3.1}. The singularities of the individual terms cancel, so that $M_\lambda$ is a $W_0$-invariant trigonometric polynomial in $\xi$ \cite[\S 10]{mac:orthogonal}. Notice that $M_\lambda$ depends on $R_0$ and $t$ only; the admissible pair $(R_0,\hat R_0)$ will enter through the spectral points at which the Macdonald spherical functions are evaluated in Section \ref{sec3.3} below.

A proof of the following orthogonality relation  for the Macdonald spherical functions can be found  in \cite[\S 10]{mac:orthogonal}. (There the relation is stated for $0<t_\alpha<1$; since---upon fixing $\lambda,\kappa$ and writing $\overline{M_\kappa(\xi)}=M_\kappa(-\xi)$ and $\Delta(\xi)=1/C(\xi)C(-\xi)$ for $\xi\in V$---both sides depend analytically on $t$ in the polydisc $|t_\alpha|<1$, it is clear that the formula persists for $t_\alpha\in(-1,1)\setminus\{0\}$.)

\begin{proposition}[Macdonald's Orthogonality Relation]\label{macdonald:prp}
For any $\lambda,\kappa\in P^+$ one has that
\begin{subequations}
\begin{equation}
\frac{1}{ (2\pi )^{n}|W_0| \operatorname{Vol}(A)} \int_{2\pi A} M_\lambda(\xi) \overline{M_\kappa (\xi)}  \Delta(\xi) \text{d}\xi
=
\begin{cases}
0 & \text{if $\lambda\neq \kappa$}\\
W_{0,\lambda}(t)  & \text{if $\lambda=\kappa$}
\end{cases} ,
\end{equation}
where $\Delta(\xi):= | C(\xi)|^{-2}$ and (cf. Remark \ref{poincare:rmk})
\begin{equation}\label{W0-product}
W_{0,\lambda}(t) =\prod_{\substack{\alpha\in R_0^+\\ \langle \lambda,\alpha^\vee\rangle =0}} 
\frac{1-t_\alpha\, t^{\langle\rho(R_0),\alpha^\vee\rangle}}{1-t^{\langle\rho(R_0),\alpha^\vee\rangle}} .
\end{equation}
\end{subequations}
\end{proposition}

\subsection{Discrete Fourier transform}\label{sec3.3}
For $\mu\in\hat P$, let $U^{(c)}_\mu:V\to\mathbb{R}$ be the Morse function
\begin{equation}\label{mf-c}
U^{(c)}_\mu(\xi):=\frac{c}{2}\langle\xi,\xi\rangle+\sum_{\alpha\in R_0^+}\frac{2}{\langle\alpha,\hat\alpha^\vee\rangle}\int_0^{\langle\xi,\alpha\rangle}v_\alpha(s)\,\text{d}s-2\pi\langle\rho(\hat R_0)+\mu,\xi\rangle ,
\end{equation}
where $\rho(\hat R_0)=\frac12\sum_{\alpha\in R_0^+}\hat\alpha$ (cf. \eqref{root-notation}) and
\begin{equation}
v_\alpha(s):=(1-t_\alpha^2)\int_0^s\frac{\text{d}u}{1-2t_\alpha\cos u+t_\alpha^2}
\end{equation}
(cf. \cite[Section 7.3]{die-ems:discrete}). The function $U^{(c)}_\mu$ is radially unbounded and strictly convex, with a $\mu$-independent positive definite Hessian $H^{(c)}(\xi):V\to V$ given by
\begin{equation}\label{hessian-c}
H^{(c)}(\xi)\eta=c\,\eta+\sum_{\alpha\in R_0^+}\frac{(1-t_\alpha^2)\langle\eta,\alpha\rangle}{1-2t_\alpha\cos\langle\xi,\alpha\rangle+t_\alpha^2}\,\hat\alpha\qquad(\eta\in V).
\end{equation}
Its unique global minimum $\xi^{(c)}_\mu$ constitutes therefore the unique solution of the critical equation $\nabla U^{(c)}_\mu(\xi)=0$:
\begin{equation}\label{critical-c}
c\,\xi+\sum_{\alpha\in R_0^+}v_\alpha\bigl(\langle\xi,\alpha\rangle\bigr)\hat\alpha=2\pi\bigl(\rho(\hat R_0)+\mu\bigr) .
\end{equation}
For $\mu\in\hat P_c$ the \emph{nodes} $\xi^{(c)}_\mu$ belong to the open alcove $2\pi A$ \eqref{Ad}, the map $\mu\mapsto\xi^{(c)}_\mu$ is injective, and $|\hat P_c|=|P_c|$ \cite[Lemma 6.2 and Proposition 7.1]{die:affine} (for $t_\alpha\in(-1,1)\setminus\{0\}$, cf. \cite[\S 2.1]{die:affine}); moreover, the restrictions of $M_\lambda$, $\lambda\in P_c$ to the nodes form a basis of the space of functions on $\{\xi^{(c)}_\mu\mid\mu\in\hat P_c\}$ \cite[Theorem 2.2]{die:affine}. For $\xi\in 2\pi A$ we define
\begin{equation}\label{norm-c}
\Delta_c(\xi):=1/\mathcal{N}_c(\xi)\quad\text{with}\quad \mathcal{N}_c(\xi):=\operatorname{Ind}(R_0,\hat R_0)\,C(\xi)C(-\xi)\det H^{(c)}(\xi) ,
\end{equation}
which is positive since $C(\xi)C(-\xi)=|C(\xi)|^2>0$ on $2\pi A$.

The following affine analog of Macdonald's orthogonality relation in Proposition \ref{macdonald:prp} is the second main result of the present work; its proof is relegated to Section \ref{sec4}.

\begin{theorem}[Affine Orthogonality Relation]\label{finite-orthogonality:thm}
For any $\lambda,\kappa\in P_c$ one has that
\begin{equation}\label{affine-orthogonality}
\boxed{\sum_{\mu\in\hat P_c} M_\lambda(\xi^{(c)}_\mu)\overline{M_\kappa(\xi^{(c)}_\mu)} \Delta_c(\xi^{(c)}_\mu)=
\begin{cases}
0 & \text{if}\ \lambda\neq\kappa ,\\[1ex]
W_\lambda(t) & \text{if}\ \lambda=\kappa .
\end{cases}}
\end{equation}
\end{theorem}

In other words, compared with Macdonald's orthogonality relation the normalized integral over $2\pi A$ with weight function $\Delta(\xi)$ is replaced by a finite sum over the nodes
$\xi^{(c)}_\mu$ with weights $\Delta_c(\xi^{(c)}_\mu)$ that incorporate the affine correction factor $1/ \det H^{(c)}(\xi)$, while the Poincar\'e series $W_{0,\lambda}(t)$ of the stabilizer of $\lambda$ in $W_0$ is replaced by that of the stabilizer $W_{\lambda}$ in the affine Weyl group $W$.
Since $|P_c|=|\hat P_c|$, Theorem \ref{finite-orthogonality:thm} states that the matrix
\begin{equation*}
\bigl(W_\lambda(t)^{-1/2}M_\lambda(\xi^{(c)}_\mu)\Delta_c(\xi^{(c)}_\mu)^{1/2}\bigr)_{\lambda\in P_c,\mu\in\hat P_c}
\end{equation*}
is unitary. The orthonormality of its columns gives rise to the following dual orthogonality relation.

\begin{corollary}[Dual Affine Orthogonality Relation]\label{dual-orthogonality:cor}
For any $\mu,\nu\in\hat P_c$ one has that
\begin{equation}\label{dual-orthogonality}
\sum_{\lambda\in P_c} M_\lambda(\xi^{(c)}_\mu)\overline{M_\lambda(\xi^{(c)}_\nu)} W_\lambda(t)^{-1}=
\begin{cases}
0 & \text{if}\ \mu\neq\nu ,\\[1ex]
\mathcal{N}_c(\xi^{(c)}_\mu) & \text{if}\ \mu=\nu .
\end{cases}
\end{equation}
\end{corollary}

We thus arrive at the following discrete Fourier transform for the Macdonald spherical functions.

\begin{corollary}[Discrete Fourier Transform]\label{dft:cor}
The map $\mathcal{F}_c$ sending $f:P_c\to\mathbb{C}$ to $\mathcal{F}_cf:\hat P_c\to\mathbb{C}$ with
\begin{subequations}
\begin{equation}\label{dft}
(\mathcal{F}_cf)(\mu):=\sum_{\lambda\in P_c}f(\lambda)\overline{M_\lambda(\xi^{(c)}_\mu)}\,W_\lambda(t)^{-1}\qquad(\mu\in\hat P_c)
\end{equation}
is a unitary isomorphism from $\ell^2\bigl(P_c,W_\lambda(t)^{-1}\bigr)$ onto $\ell^2\bigl(\hat P_c,\Delta_c(\xi^{(c)}_\mu)\bigr)$, with inversion formula
\begin{equation}\label{dft-inversion}
f(\lambda)=\sum_{\mu\in\hat P_c}(\mathcal{F}_cf)(\mu)\,M_\lambda(\xi^{(c)}_\mu)\,\Delta_c(\xi^{(c)}_\mu)\qquad(\lambda\in P_c),
\end{equation}
and Parseval identity
\begin{equation}\label{dft-parseval}
\sum_{\lambda\in P_c}|f(\lambda)|^2\,W_\lambda(t)^{-1}=\sum_{\mu\in\hat P_c}|(\mathcal{F}_cf)(\mu)|^2\,\Delta_c(\xi^{(c)}_\mu) .
\end{equation}
\end{subequations}
\end{corollary}

\begin{remark}\label{spectral:rmk}
The discrete Fourier transform $\mathcal{F}_c$ also has a spectral interpretation. By \cite[Proposition 7.1]{die:affine}, the functions $\lambda\mapsto M_\lambda(\xi^{(c)}_\mu)$, $\mu\in\hat P_c$, constitute a basis of the space $\mathbb{C}(P_c)$ of functions $f:P_c\to\mathbb{C}$ consisting of joint eigenfunctions for a commuting family of difference operators $L_\omega$ ($\omega\in P^+$) on $\mathbb{C}(P_c)$, with eigenvalues $m_\omega(\xi^{(c)}_\mu)$, where $m_\omega(\xi):=\sum_{\nu\in W_0\omega}e^{\mathrm{i}\langle\xi,\nu\rangle}$. By the inversion formula \eqref{dft-inversion}, $\mathcal{F}_c$ thus diagonalizes these operators: $(\mathcal{F}_cL_\omega f)(\mu)=m_\omega(\xi^{(c)}_\mu)(\mathcal{F}_cf)(\mu)$. For the admissible pair $(R_0,R_0^\vee)$, the operators $L_\omega$ correspond (upon matching notations) to the integrable discrete Laplacians on the dilated alcove $P_c$ with Robin-type boundary interactions at the walls studied in \cite[Sections 6 and 7]{die-ems:discrete}; the continuum limit of Section \ref{sec5} is the counterpart, at the level of the orthogonality relations, of the (formal) convergence of these lattice Robin Laplacians to the Robin Laplacian on the Weyl alcove.
\end{remark}

\begin{remark}\label{conjectures:rmk}
In the case $\hat R_0=R_0^\vee$ (i.e. for $R$ of the form $S(R_0^\vee)$, cf. Remark \ref{kac:rem}), the dual orthogonality relation in Corollary \ref{dual-orthogonality:cor} confirms (upon matching notations, with $t_\alpha=\tau^2_{\alpha^\vee}$) the norm formula for the periodic Macdonald spherical functions conjectured in \cite[Conjecture 8.6]{die-ems:discrete}, together with the orthogonality left open in \cite[Section 8.3]{die-ems:discrete}. For $R_0$ of type $A_n$, Theorem \ref{finite-orthogonality:thm} confirms the formula for the discrete orthogonality measure of the Hall--Littlewood polynomials conjectured in \cite[Conjecture 2]{die:finite-dimensional}, and in this case Theorem \ref{finite-orthogonality:thm} and Corollary \ref{dual-orthogonality:cor} reduce to the affine orthogonality relations for the Hall--Littlewood polynomials in Theorem 2.2 and Corollary 2.3 of \cite{die:gaudin}, respectively.
\end{remark}

\begin{remark}\label{nodes:rmk}
The nodes satisfy the bounds
\begin{subequations}
\begin{equation}\label{node-bounds}
\frac{2\pi\langle\rho(\hat R_0)+\mu,\alpha\rangle}{c+K_-(t)}\leq\langle\xi^{(c)}_\mu,\alpha\rangle\leq\frac{2\pi\langle\rho(\hat R_0)+\mu,\alpha\rangle}{c+K_+(t)},\qquad\forall\alpha\in R_0^+ ,
\end{equation}
where
\begin{equation}
K_\pm(t):=\frac{1}{n}\sum_{\alpha\in R_0^+}\langle\alpha,\hat\alpha\rangle\,\frac{1\mp |t_\alpha|}{1\pm |t_\alpha|} .
\end{equation}
\end{subequations}
For $\hat R_0=R_0^\vee$ this is \cite[Proposition 7.3]{die-ems:discrete} (where, with $t_\alpha=\tau^2_{\alpha^\vee}$, the parameters range over $t_\alpha\in(-1,1)$, cf. \cite[Eq. (7.1)]{die-ems:discrete}); the proof in the general case is analogous. The same proposition shows that the nodes depend analytically on the parameters $t_\alpha$ and that
\begin{equation}\label{node-limits}
\lim_{t\to 0}\xi^{(c)}_\mu=\frac{2\pi}{c+h}\bigl(\rho(\hat R_0)+\mu\bigr)\qquad\text{and}\qquad \lim_{t\to 1}\xi^{(c)}_\mu=\frac{2\pi}{c}\mu ,
\end{equation}
where $h:=\frac{1}{n}\sum_{\alpha\in R_0^+}\langle\alpha,\hat\alpha\rangle=\langle\rho(R_0),\hat\theta\rangle+1$ is the Coxeter number of the affine root system $R$ \cite[Eq. (4.7)]{die:affine}; i.e. $h$ is the Coxeter number $\langle\rho(R_0),\vartheta^\vee\rangle+1$ of $R_0$ if $\hat R_0=R_0^\vee$, and the dual Coxeter number $h^\vee=\langle\rho(R_0),\varphi^\vee\rangle+1$ of $R_0$ if $\hat R_0=u_\varphi R_0$. In the present work these bounds will not be required.
\end{remark}

\begin{remark}\label{t0-limit:rmk}
For $t\to 0$ the Macdonald spherical function $M_\lambda$ \eqref{msf-decomposition} reduces to the character of the irreducible representation with highest weight $\lambda$ of the simple Lie algebra with root system $R_0$, given by Weyl's character formula
\begin{subequations}
\begin{align}
\chi_\lambda(\xi)&=\sum_{w\in W_0}e^{\mathrm{i}\langle w\xi,\lambda\rangle}\prod_{\alpha\in R_0^+}(1-e^{-\mathrm{i}\langle w\xi,\alpha\rangle})^{-1} \nonumber \\
&=\frac{1}{\delta(\xi)}\sum_{w\in W_0}\det(w)\,e^{\mathrm{i}\langle w\xi,\lambda+\rho(R_0)\rangle},\label{weyl-character}
\end{align}
where
\begin{equation}\label{weyl-denominator}
\delta(\xi):=\prod_{\alpha\in R_0^+}\bigl(e^{\mathrm{i}\langle\xi,\alpha\rangle/2}-e^{-\mathrm{i}\langle\xi,\alpha\rangle/2}\bigr)=\sum_{w\in W_0}\det(w)\,e^{\mathrm{i}\langle w\xi,\rho(R_0)\rangle}
\end{equation}
\end{subequations}
denotes the Weyl denominator.
Moreover, $W_\lambda(t)\to 1$, the Hessian \eqref{hessian-c} becomes $(c+h)\,\mathrm{Id}$, so that $\Delta_c(\xi)$ becomes $|\delta(\xi)|^2/\bigl(\operatorname{Ind}(R_0,\hat R_0)(c+h)^n\bigr)$, and by \eqref{node-limits} the nodes become the equidistant points $\xi^{(c)}_\mu=\frac{2\pi}{c+h}(\rho(\hat R_0)+\mu)$. At $t=0$ Theorem \ref{finite-orthogonality:thm} thus degenerates into the discrete orthogonality relation
\begin{equation}\label{character-orthogonality}
\sum_{\mu\in\hat P_c}\chi_\lambda(\xi^{(c)}_\mu)\overline{\chi_\kappa(\xi^{(c)}_\mu)}\,|\delta(\xi^{(c)}_\mu)|^2=\operatorname{Ind}(R_0,\hat R_0)\,(c+h)^n\,\delta_{\lambda,\kappa}\qquad(\lambda,\kappa\in P_c),
\end{equation}
for the characters evaluated at elements of finite order of the corresponding compact simple Lie group, with respect to the weight function $|\delta(\xi)|^2$.
If $\hat R_0=u_\varphi R_0$, then $\hat P=u_\varphi P$, the nodes lie on a refinement of the weight lattice, $h$ is the dual Coxeter number of $R_0$, and the orthogonality relation \eqref{character-orthogonality} amounts to the unitarity of the Kac--Peterson modular $S$-matrix of the untwisted affine Lie algebra $\hat{\mathfrak g}$ at level $c$ \cite[\S 13.8]{kac:infinite-dimensional}, \cite[Section 4]{die:affine}; the corresponding discrete Fourier transform was studied in \cite{hri-wal:weight-lattice}. If $\hat R_0=R_0^\vee$, then $\hat P=P^\vee$, the nodes lie on a refinement of the coweight lattice, $h$ is the Coxeter number of $R_0$, and \eqref{character-orthogonality} amounts to \cite[Proposition 5.4]{hri-pat:discretization}, where the corresponding discrete Fourier transform was studied (cf. also \cite[Eq. (37)]{moo-pat:cubature}). Theorem \ref{finite-orthogonality:thm} and Corollary \ref{dft:cor} may thus be viewed as $t$-deformations of these orthogonality relations and discrete Fourier transforms for Weyl characters.
\end{remark}

\section{Proof of the affine orthogonality relation}\label{sec4}
The proof of Theorem \ref{finite-orthogonality:thm} follows the strategy of \cite[Section 3]{die:gaudin}, where the case of $R_0$ of type $A$ was handled. First, the left-hand side of the affine orthogonality relation \eqref{affine-orthogonality} is rewritten---by means of a Poisson summation formula pulled back along the Bethe map---as a series of twisted versions of the constant term in Macdonald's orthogonality relation, labeled by the coroot lattice $\hat Q^\vee$ (Section \ref{sec4.2}). The term labeled by $p=0$ reproduces Macdonald's orthogonality relation with norm $W_{0,\lambda}(t)$. With the aid of a grading of the pertinent Laurent series it is shown that all but finitely many of the remaining terms vanish, and that the surviving terms are governed by a Levi branching of the Macdonald spherical functions (Section \ref{sec4.3}). The resulting correction terms combine with $W_{0,\lambda}(t)$ into the Poincar\'e series $W_\lambda(t)$ of the affine stabilizer by virtue of the Kilmoyer--Solomon double coset decomposition (Section \ref{sec4.4}).

Throughout this section $t_\alpha\in(-1,1)\setminus\{0\}$ ($\alpha\in R_0$). We will employ levels that are shifted by the Coxeter number of $R$:
\begin{equation}\label{h-chat}
\hat c:=c+h ,
\end{equation}
with $h\in\mathbb{Z}_{>0}$ the Coxeter number of $R$ (cf. Remark \ref{nodes:rmk}), and write $w_0$ for the longest element of $W_0$. 
For $\alpha\in R_0$ we have $\hat\alpha=u_\alpha\alpha$ with $u_\alpha:=\frac{\langle \alpha,\hat\alpha\rangle}{\langle\alpha,\alpha\rangle}>0$ (so $u_\alpha$ depends only on the length of $\alpha$), and we denote by $\hat m_1,\ldots,\hat m_n\in\mathbb{Z}_{>0}$ the coefficients of
\begin{equation}\label{theta-hat-expansion}
\hat\theta=\sum_j\hat m_j\hat\alpha_j, 
\end{equation}
by $\omega_j$, $\omega^\vee_j$ and $\hat\omega^\vee_j$ ($j=1,\ldots,n$) the fundamental weights of $R_0$, the fundamental coweights of $R_0$, and the fundamental coweights of $\hat R_0$, respectively, i.e. the bases of $P$, $P^\vee$ and $\hat P^\vee$ determined by
\begin{equation}\label{fundamental-weights}
\langle\omega_j,\alpha_k^\vee\rangle=\langle\omega_j^\vee,\alpha_k\rangle=\langle\hat\omega_j^\vee,\hat\alpha_k\rangle=\delta_{j,k}\qquad(1\leq j,k\leq n)
\end{equation}
(so $\hat\omega_j^\vee=u_{\alpha_j}^{-1}\omega_j^\vee$; as usual, the $\vee$ in $\omega_j^\vee$ and $\hat\omega_j^\vee$ refers to this duality and not to the operation $x\mapsto x^\vee$ of Section \ref{sec2}).

\subsection{Preliminaries}\label{sec4.1}
The following lemma collects inclusion relations between the various root and weight lattices and also identifies some helpful properties of the Weyl vector $\rho(\hat R_0)$.

\begin{lemma}[Lattices and Weyl Vector]\label{lattices:lem}
The following hold:
\begin{itemize}
\item[(i)] $\hat Q^\vee\subset Q\subset P$ and $Q^\vee\subset \hat P$; moreover, $P$ and $Q^\vee$, as well as $\hat P$ and $\hat Q^\vee$, are dual lattices with respect to $\langle\cdot,\cdot\rangle$, and $|P/\hat Q^\vee|=\operatorname{Ind}(R_0,\hat R_0)= \operatorname{Ind}(\hat R_0, R_0)=|\hat P/Q^\vee|$.
\item[(ii)] For all $x\in V$:
$\sum_{\alpha\in R_0^+}\langle x,\alpha\rangle\hat\alpha=h\,x$ and $\sum_{\alpha\in R_0^+}\langle x,\hat\alpha\rangle\alpha=h\,x$.
\item[(iii)] For $\sigma\in\hat P$ one has $\langle \sigma,\alpha_j\rangle\in \langle \rho(\hat R_0),\alpha_j\rangle\,\mathbb{Z}$ ($j=1,\ldots ,n$) and $\langle \sigma,\varphi\rangle\in\mathbb{Z}$, where $\langle\rho(\hat R_0),\alpha_j\rangle>0$ and $\langle\rho(\hat R_0),\varphi\rangle=h-1$.
\end{itemize}
\end{lemma}
\begin{proof}
(i) The inclusions $\hat Q^\vee\subset Q\subset P$ were noted in Section \ref{sec3.1}; for $\nu\in Q^\vee$ we get $\langle\nu,\hat\alpha^\vee\rangle=m_\alpha\langle\nu,\alpha\rangle\in\mathbb{Z}$, i.e. $Q^\vee\subset\hat P$. The duality statements are immediate from the definitions of the weight lattices, 
and the symmetry $\operatorname{Ind}(\hat{R}_0, R_0)=\operatorname{Ind}(R_0,\hat R_0)$ follows in turn from 
the equality between the indices of $\Lambda_2\subset\Lambda_1$ and their dual lattices $\Lambda_1^*\subset\Lambda_2^*$: 
$|\Lambda_1/\Lambda_2|=|\Lambda_2^*/\Lambda_1^*|$.
(ii) The linear map $x\mapsto\sum_{\alpha\in R_0^+}\langle x,\alpha\rangle\hat\alpha$ is $W_0$-equivariant (the summands for $\alpha$ and $-\alpha$ coincide), so by Schur's lemma it is a scalar multiple of the identity. By taking the trace it is seen that the scalar factor is $h$, while the second map is the transpose of the first.
(iii) Since $\rho(\hat R_0)$ is the half-sum of the positive roots of $\hat R_0$, one has $\langle\rho(\hat R_0),\hat\alpha_j^\vee\rangle=1$, whence $\langle\rho(\hat R_0),\alpha_j\rangle=1/m_{\alpha_j}$ and $\langle \sigma,\alpha_j\rangle=\langle \sigma,\hat\alpha_j^\vee\rangle/m_{\alpha_j}\in m_{\alpha_j}^{-1}\mathbb{Z}$. Since $\varphi$ is long, $m_\varphi=1$ and $\langle \sigma,\varphi\rangle=\langle \sigma,\hat\varphi^\vee\rangle\in\mathbb{Z}$. Finally, $\langle\alpha,\hat\alpha\rangle=2/m_\alpha$, so $h=\frac1n\sum_{\alpha\in R_0}m_\alpha^{-1}$, which equals $\langle\rho(\hat R_0),\varphi\rangle+1$ (cf. Remark \ref{nodes:rmk}).
\end{proof}

Let $\mathbb{T}:=V/2\pi Q^\vee$. For $\beta\in P$ the function
\begin{equation*}
z^\beta:=e^{\mathrm{i}\langle\beta,\xi\rangle}
\end{equation*} is a character of $\mathbb{T}$, and following Macdonald \cite[\S 3]{mac:orthogonal} we will view functions of $\xi$ built from such characters as functions of
 $z=e^{\mathrm{i}\xi}$.
 Concretely, the map $\xi\mapsto z=(z_1,\ldots ,z_n)$, with $z_j:=e^{\mathrm{i}\langle\omega_j,\xi\rangle}$ in terms of the fundamental weights \eqref{fundamental-weights}, identifies $\mathbb{T}$ with $(S^1)^n\subset(\mathbb{C}^*)^n$, and
  $z^\beta=\prod_{j=1}^n z_j^{\beta_j}$ for $\beta=\sum_{j=1}^n\beta_j\omega_j\in P$.
 For instance, employing a customary abuse of notation, we write $C(z)$, $M_\lambda(z)$ and $M_\lambda(z^{-1})$, where $C(e^{\mathrm{i}\xi}):=C(\xi)$, $M_\lambda(e^{\mathrm{i}\xi}):=M_\lambda(\xi)$, and thus $M_\lambda(e^{-\mathrm{i}\xi})=M_\lambda(-\xi)=\overline{M_\lambda(\xi)}$ for $\xi\in V$ (as $M_\lambda$ has real coefficients). Let
\begin{equation}\label{weight-fn}
D(z):=\prod_{\alpha\in R_0}\frac{1-z^\alpha}{1-t_\alpha z^\alpha} ,
\end{equation}
so that $D(e^{\mathrm{i}\xi})=1/C(\xi)C(-\xi)=\Delta(\xi)$ for $\xi\in V$ (with $\Delta$ extended continuously to all of $V$). 
Since $|t_\alpha|<1$, the functions $1/C(z^{\pm1})$, $D(z)$, $M_\lambda(z^{\pm 1})$ and $E_p(z)$ \eqref{Ep} below are holomorphic in a complex tubular neighborhood of $\mathbb{T}$, i.e. for $z=e^{\mathrm{i}\xi}$ with $\xi\in V+\mathrm{i}U$ where $U$ is a sufficiently small neighborhood of $0$ in $V$ (for $M_\lambda$ because it is a Laurent polynomial, cf. Section \ref{sec3.2}), so we may identify any product of these building blocks with its absolutely convergent Laurent expansion $f(z)=\sum_{\beta\in P}f_\beta z^\beta$ on $\mathbb{T}$. The constant term
\begin{equation}\label{CT}
\operatorname{CT}[f]:=f_0=\frac{1}{\operatorname{Vol}(\mathbb{T})}\int_{\mathbb{T}}f(e^{\mathrm{i}\xi})\,\text{d}\xi
\end{equation}
is the mean value of $f$ over $\mathbb{T}$. For $\lambda\in P^+$ we put $\lambda^*:=-w_0\lambda\in P^+$; then
\begin{equation}\label{M-dual}
M_\lambda(z^{-1})=M_{\lambda^*}(z)
\end{equation}
(by the $W_0$-invariance of $M_\lambda$ and of $t$, as $-w_0$ permutes $R_0^+$), $W_{0,\lambda^*}(t)=W_{0,\lambda}(t)$, and $\lambda\in P_c$ implies $\lambda^*\in P_c$ (as $-w_0$ also fixes $\hat\theta$).

For $p\in P^+$, we denote by
\begin{subequations}
\begin{equation}\label{levi-R}
R_{L_p}:=\{\alpha\in R_0\mid\langle\alpha,p\rangle=0\}
\end{equation}
the corresponding Levi subsystem, with positive roots $R_{L_p}^+:=R_{L_p}\cap R_0^+$, negative roots $R_{L_p}^-:=-R_{L_p}^+$, and Weyl group
\begin{equation}\label{levi-W}
W_{L_p}=\{w\in W_0\mid wp=p\}\ \bigl(=W_{0,p}\bigr). 
\end{equation}
\end{subequations}
When $p$ is fixed we abbreviate $L:=L_p$ (so $R_L=R_{L_p}$, $W_L=W_{L_p}$, etc.), and put
\begin{equation}\label{levi-functions}
\begin{gathered}
C_L(z):=\prod_{\alpha\in R_L^+}\frac{1-t_\alpha z^{-\alpha}}{1-z^{-\alpha}},\quad D_L(z):=\prod_{\alpha\in R_L}\frac{1-z^\alpha}{1-t_\alpha z^\alpha},\\
M^L_\lambda(z):=\sum_{w\in W_L}w\bigl(z^\lambda C_L(z)\bigr),
\end{gathered}
\end{equation}
where $W_0$ acts on functions of $z$ via $w(z^\beta):=z^{w\beta}$. For $p=0$ one has $C_L(z)=C(z)$, $D_L(z)=D(z)$ and $M^L_\lambda(z)=M_\lambda(z)$.

\begin{lemma}[Constant Term Form of Macdonald's Orthogonality Relation]\label{macdonald-ct:lem}
Let $p\in P^+$ and let $\lambda,\kappa\in P$ be $L$-dominant, i.e. $\langle\lambda,\alpha\rangle,\langle\kappa,\alpha\rangle\geq 0$ for all $\alpha\in R_L^+$. Then
\begin{equation}\label{macdonald-ct}
\frac{1}{|W_L|}\operatorname{CT}\bigl[M^L_\lambda(z)M^L_\kappa(z^{-1})D_L(z)\bigr]=\delta_{\lambda,\kappa}\,W_{L,\lambda}(t),
\end{equation}
where $W_{L,\lambda}:=\{w\in W_L\mid w\lambda=\lambda\}$ (and $L=L_p$).
\end{lemma}
\begin{proof}
For $p=0$ this is Macdonald's orthogonality relation in Proposition \ref{macdonald:prp}: since the integrand is $W_0$-invariant and $2\pi A$ is a fundamental domain for the action of $W_0\ltimes\tau(2\pi Q^\vee)$ on $V$, one has $\operatorname{Vol}(\mathbb{T})=(2\pi)^n|W_0|\operatorname{Vol}(A)$ and the mean value over $\mathbb{T}$ is the normalized integral over $2\pi A$ (cf. \eqref{CT}). For general $p$ the Laurent coefficients of $M_\lambda^L(z)$ and $D_L(z)$ are supported in $\lambda+\mathbb{Z}R_L$ and $\mathbb{Z}R_L$, respectively. Hence, the identity follows in this case by factorization: the Laurent coefficients $f_\beta$ of the integrand vanish unless $\beta\in\lambda-\kappa+\mathbb{Z}R_L$, so its constant term vanishes unless $\lambda-\kappa\in\mathbb{Z}R_L$. In that case $\lambda$ and $\kappa$---and hence all $w\lambda$, $w\kappa$ with $w\in W_L$---have the same orthogonal projection onto $(\operatorname{Span}R_L)^\perp$, and the product $M^L_\lambda(z)M^L_\kappa(z^{-1})$ is equal to the corresponding product for the projections $\lambda_L,\kappa_L$ of $\lambda,\kappa$ onto $\operatorname{Span}R_L$ (which are dominant weights of $R_L$). The identity thus reduces to Macdonald's orthogonality relation for the (possibly reducible) root system $R_L$, which follows from Proposition \ref{macdonald:prp} applied to its irreducible components (the functions \eqref{levi-functions}, $W_{L,\lambda}(t)$ and the constant term all factorize over these components).
\end{proof}

\subsection{Bethe map and Poisson summation}\label{sec4.2}
Let $\Phi:V\to V$ be the \emph{Bethe map}
\begin{equation}\label{bethe-map}
\Phi(\xi):=\frac{1}{2\pi}\Bigl(c\,\xi+\sum_{\alpha\in R_0^+}v_\alpha\bigl(\langle\xi,\alpha\rangle\bigr)\hat\alpha\Bigr) ,
\end{equation}
so that the critical equation \eqref{critical-c} reads $\Phi(\xi^{(c)}_\mu)=\rho(\hat R_0)+\mu$. The group $W_0\ltimes\tau(\hat cQ^\vee)$ acts on $V$ and preserves $\hat P$ (as $Q^\vee\subset\hat P$ by Lemma \ref{lattices:lem} (i) and $\hat c\in\mathbb{Z}$); a point $\sigma\in\hat P$ is called \emph{regular} if it is not fixed by any reflection of this group, i.e. if $\langle \sigma,\alpha\rangle\not\in\hat c\,\mathbb{Z}$ for all $\alpha\in R_0$.

\begin{lemma}[Bethe Map]\label{bethe-map:lem}
The map $\Phi$ \eqref{bethe-map} enjoys the following properties.
\begin{itemize}
\item[(i)] $\Phi$ is a diffeomorphism of $V$, and its Jacobian is $J(\xi)=(2\pi)^{-n}\det H^{(c)}(\xi)$.
\item[(ii)] $\Phi(w\xi)=w\Phi(\xi)$ for $w\in W_0$, and $\Phi(\xi+2\pi\nu)=\Phi(\xi)+\hat c\,\nu$ for $\nu\in Q^\vee$. In particular, $J$ is invariant with respect to the action of $W_0\ltimes\tau(2\pi Q^\vee)$.
\item[(iii)] If $\sigma\in\hat P$ is not regular, then $\Delta(\xi)=0$ for $\xi=\Phi^{-1}(\sigma)$.
\item[(iv)] The regular points of $\hat P$ are the points $w(\rho(\hat R_0)+\mu)+\hat c\nu$ with $(w,\mu,\nu)\in W_0\times\hat P_c\times Q^\vee$, and the triple $(w,\mu,\nu)$ is uniquely determined by the point. In particular, the classes of regular points in $\hat P/\hat cQ^\vee$ are in bijection with $W_0\times\hat P_c$, and $\Phi^{-1}\bigl(w(\rho(\hat R_0)+\mu)+\hat c\nu\bigr)=w\xi^{(c)}_\mu+2\pi\nu$. Moreover, $|\hat P/\hat c Q^\vee|=\hat c^{\,n}\operatorname{Ind}(R_0,\hat R_0)$.
\end{itemize}
\end{lemma}
\begin{proof}
(i) One has $2\pi\Phi=\nabla U^{(c)}_\mu+2\pi(\rho(\hat R_0)+\mu)$, so the Jacobi matrix of $2\pi\Phi$ is the positive definite Hessian $H^{(c)}$ \eqref{hessian-c}. Since $U^{(c)}_\mu$ is strictly convex and radially unbounded for every $\mu\in V$, the equation $\Phi(\xi)=y$ has a unique solution for every $y\in V$, so $\Phi$ is a diffeomorphism by the inverse function theorem.
(ii) The equivariance with respect to $W_0$ holds because $\widehat{w\alpha}=w\hat\alpha$, $t_{w\alpha}=t_\alpha$ and $v_\alpha$ is odd (so in \eqref{bethe-map} the sum over $R_0^+$ is equal to half the sum over $R_0$). Moreover, the integrand of $v_\alpha$ is $2\pi$-periodic with integral $2\pi$ over a period, so $v_\alpha(s+2\pi k)=v_\alpha(s)+2\pi k$ for $k\in\mathbb{Z}$. For $\nu\in Q^\vee$ one has $\langle\nu,\alpha\rangle\in\mathbb{Z}$, whence $\Phi(\xi+2\pi\nu)=\Phi(\xi)+c\nu+\sum_{\alpha\in R_0^+}\langle\nu,\alpha\rangle\hat\alpha=\Phi(\xi)+(c+h)\nu$ by Lemma \ref{lattices:lem} (ii).
(iii) If $\sigma$ is fixed by the reflection $y\mapsto s_\alpha y+\hat c k\alpha^\vee$ ($\alpha\in R_0^+$, $k\in\mathbb{Z}$), then by (ii) $\xi:=\Phi^{-1}(\sigma)$ is fixed by $\xi\mapsto s_\alpha\xi+2\pi k\alpha^\vee$, i.e. $\langle\xi,\alpha\rangle=2\pi k$. Hence $e^{\mathrm{i}\langle\xi,\alpha\rangle}=1$, so that $\Delta(\xi)=D(e^{\mathrm{i}\xi})=0$ because of the factor $1-z^\alpha$ of $D(z)$.
(iv) The reflection hyperplanes of $W_0\ltimes\tau(\hat cQ^\vee)$ are $\langle y,\alpha\rangle=\hat c k$ ($\alpha\in R_0^+$, $k\in\mathbb{Z}$), so its open fundamental alcove is $\{y\in V\mid \langle y,\alpha_j\rangle>0\ (j=1,\ldots,n),\ \langle y,\varphi\rangle<\hat c\}$ and the regular points are the translates of the points of $\hat P$ in this alcove, each translate being realized by a unique group element. By Lemma \ref{lattices:lem} (iii), a point $\sigma=\rho(\hat R_0)+\mu$ with $\mu\in\hat P$ lies in the open alcove iff $\langle\mu,\alpha_j\rangle\geq 0$ ($j=1,\ldots,n$) and $\langle\mu,\varphi\rangle\leq \hat c-1-(h-1)=c$, i.e. iff $\mu\in\hat P_c$ (as $\langle\mu,\alpha\rangle\leq\langle\mu,\varphi\rangle$ for $\mu$ dominant and $\alpha\in R_0^+$). The formula for $\Phi^{-1}$ follows from (ii), and $|\hat P/\hat cQ^\vee|=|\hat P/Q^\vee|\,|Q^\vee/\hat cQ^\vee|=\hat c^{\,n}\operatorname{Ind}(R_0,\hat R_0)$ by Lemma \ref{lattices:lem} (i) (as $\hat cQ^\vee\subset Q^\vee\subset\hat P$).
\end{proof}

The following proposition expresses the left-hand side of the affine orthogonality relation as a series, indexed by $\hat Q^\vee$, of twisted versions of the constant term in Lemma \ref{macdonald-ct:lem}; the term $p=0$ reproduces the untwisted constant term itself. It results from the Poisson summation formula on the torus $V/\hat cQ^\vee$, pulled back to $\mathbb{T}$ by means of the Bethe map $\Phi$.

\begin{proposition}[Poisson Summation Expansion]\label{poisson:prp}
For $\lambda,\kappa\in P_c$:
\begin{subequations}
\begin{equation}\label{poisson}
\sum_{\mu\in\hat P_c}M_\lambda(\xi^{(c)}_\mu)\overline{M_\kappa(\xi^{(c)}_\mu)}\,\Delta_c(\xi^{(c)}_\mu)=\sum_{p\in\hat Q^\vee}\frac{1}{|W_0|}\operatorname{CT}\bigl[M_\lambda(z)M_\kappa(z^{-1})D(z)E_p(z)\bigr],
\end{equation}
where
\begin{equation}\label{Ep}
E_p(z):=z^{-\hat c p}A_p(z)\qquad\text{with}\qquad A_p(z):=\prod_{\alpha\in R_0}(1-t_\alpha z^\alpha)^{\langle p,\hat\alpha\rangle} .
\end{equation}
Here the series on the right-hand side converges absolutely, and for $\xi\in V$ and $w\in W_0$:
\begin{equation}\label{Ep-props}
E_p(e^{\mathrm{i}\xi})=e^{-2\pi\mathrm{i}\langle p,\Phi(\xi)\rangle}\qquad\text{and}\qquad E_{wp}(e^{\mathrm{i}\xi})=E_p(e^{\mathrm{i}w^{-1}\xi}).
\end{equation}
\end{subequations}
The term $p=0$ on the right-hand side of \eqref{poisson} equals $\delta_{\lambda,\kappa}W_{0,\lambda}(t)$.
\end{proposition}
\begin{proof}
Let $g(\xi):=M_\lambda(e^{\mathrm{i}\xi})M_\kappa(e^{-\mathrm{i}\xi})D(e^{\mathrm{i}\xi})$, and $\tilde g:=(g/J)\circ\Phi^{-1}$. By Lemma \ref{bethe-map:lem} (i), (ii), the functions $g$ and $\tilde g$ are smooth and descend to the tori $\mathbb{T}=V/2\pi Q^\vee$ and $V/\hat cQ^\vee$, respectively. The characters of the latter torus are $y\mapsto e^{2\pi\mathrm{i}\langle p,y\rangle}$ with $p\in\hat c^{-1}P$ (Lemma \ref{lattices:lem} (i)), and such a character is trivial on the finite subgroup $\hat P/\hat cQ^\vee$ iff $p\in\hat P^*=\hat Q^\vee$, so that by the Schur orthogonality of the characters of this finite abelian group
\begin{equation*}
\sum_{\sigma\in\hat P/\hat cQ^\vee}e^{2\pi\mathrm{i}\langle p,\sigma\rangle}=\begin{cases}|\hat P/\hat cQ^\vee|&\text{if}\ p\in\hat Q^\vee,\\ 0&\text{otherwise}.\end{cases}
\end{equation*}
Summing the absolutely convergent Fourier series
\begin{equation*}
\tilde g(y)=\sum_{p\in\hat c^{-1}P}\tilde g_p\,e^{2\pi\mathrm{i}\langle p,y\rangle},\qquad \tilde g_p:=\frac{1}{\operatorname{Vol}(V/\hat cQ^\vee)}\int_{V/\hat cQ^\vee}\tilde g(y)e^{-2\pi\mathrm{i}\langle p,y\rangle}\,\text{d}y ,
\end{equation*}
over $\sigma\in\hat P/\hat cQ^\vee$ thus yields the Poisson summation formula
\begin{subequations}
\begin{align}
\sum_{\sigma\in\hat P/\hat cQ^\vee}\tilde g(\sigma)&=\frac{|\hat P/\hat cQ^\vee|}{\operatorname{Vol}(V/\hat cQ^\vee)}\sum_{p\in\hat Q^\vee}\int_{V/\hat cQ^\vee}\tilde g(y)e^{-2\pi\mathrm{i}\langle p,y\rangle}\,\text{d}y \nonumber\\
&\stackrel{(a)}{=}\frac{\operatorname{Ind}(R_0,\hat R_0)}{\operatorname{Vol}(V/Q^\vee)}\sum_{p\in\hat Q^\vee}\int_{\mathbb{T}}g(\xi)E_p(e^{\mathrm{i}\xi})\,\text{d}\xi \nonumber \\
&\stackrel{(b)}{=} (2\pi)^n\operatorname{Ind}(R_0,\hat R_0)\sum_{p\in\hat Q^\vee}\operatorname{CT}\bigl[M_\lambda(z)M_\kappa(z^{-1})D(z)E_p(z)\bigr]. \label{Rh}
\end{align}
For (a) we substituted $y=\Phi(\xi)$, $\text{d}y=J(\xi)\text{d}\xi$, used the first identity of \eqref{Ep-props} and Lemma \ref{bethe-map:lem} (iv); for (b) we used that $\operatorname{Vol}(\mathbb{T})=(2\pi)^n\operatorname{Vol}(V/Q^\vee)$. On the other hand, in the sum $\sum_{\sigma\in\hat P/\hat cQ^\vee}\tilde g(\sigma)$
the nonregular classes do not contribute and each regular class corresponds to a unique pair $(w,\mu)\in W_0\times\hat P_c$ with $\Phi^{-1}(\sigma)\in w\xi^{(c)}_\mu+2\pi Q^\vee$ (by Lemma \ref{bethe-map:lem} (iii), (iv)). The invariance of $g$ and $J$ with respect to $W_0\ltimes\tau(2\pi Q^\vee)$ then gives
\begin{equation}
\sum_{\sigma\in\hat P/\hat cQ^\vee}\tilde g(\sigma)=(2\pi)^n|W_0|\sum_{\mu\in\hat P_c}\frac{g(\xi^{(c)}_\mu)}{\det H^{(c)}(\xi^{(c)}_\mu)}. \label{Lh}
\end{equation}
\end{subequations}
Comparing the expressions \eqref{Rh} and \eqref{Lh} yields \eqref{poisson}, since
\begin{equation*}
\frac{g(\xi^{(c)}_\mu)}{\det H^{(c)}(\xi^{(c)}_\mu)}=\operatorname{Ind}(R_0,\hat R_0)\,M_\lambda(\xi^{(c)}_\mu)\overline{M_\kappa(\xi^{(c)}_\mu)}\,\Delta_c(\xi^{(c)}_\mu) 
\end{equation*}
 (by \eqref{norm-c} and \eqref{weight-fn}).

Finally, to verify the first identity of \eqref{Ep-props}, one observes that $2\pi\langle p,\Phi(\xi)\rangle=c\langle p,\xi\rangle+\sum_{\alpha\in R_0^+}\langle p,\hat\alpha\rangle v_\alpha(\langle\xi,\alpha\rangle)$ with $\langle p,\hat\alpha\rangle\in\mathbb{Z}$ (as $p\in\hat Q^\vee$ and $\hat\alpha\in\hat P$), and that
\begin{equation*}
e^{\mathrm{i}v_\alpha(s)}=\frac{e^{\mathrm{i}s}-t_\alpha}{1-t_\alpha e^{\mathrm{i}s}}=e^{\mathrm{i}s}\,\frac{1-t_\alpha e^{-\mathrm{i}s}}{1-t_\alpha e^{\mathrm{i}s}}
\end{equation*}
(both sides equal $1$ at $s=0$ and have the same logarithmic derivative). Hence, at $z=e^{\mathrm{i}\xi}$,
\begin{equation*}
e^{-2\pi\mathrm{i}\langle p,\Phi(\xi)\rangle}=z^{-cp}\prod_{\alpha\in R_0^+}z^{-\langle p,\hat\alpha\rangle\alpha}\Bigl(\frac{1-t_\alpha z^\alpha}{1-t_\alpha z^{-\alpha}}\Bigr)^{\langle p,\hat\alpha\rangle}=z^{-\hat cp}A_p(z),
\end{equation*}
because $\sum_{\alpha\in R_0^+}\langle p,\hat\alpha\rangle\alpha=hp$ (Lemma \ref{lattices:lem} (ii)). The covariance in \eqref{Ep-props} is thus inherited from the first identity and the $W_0$-equivariance of $\Phi$ (Lemma \ref{bethe-map:lem} (ii)), while for $p=0$ one has $E_0=1$, whence the corresponding term in \eqref{poisson} equals $\delta_{\lambda,\kappa}W_{0,\lambda}(t)$ by Lemma \ref{macdonald-ct:lem}.
\end{proof}

\begin{remark}\label{t0:rmk}
For $t=0$ the Bethe map is linear, $\Phi(\xi)=\frac{\hat c}{2\pi}\xi$, and $E_p(z)=z^{-\hat cp}$, while $M_\lambda(z)$ becomes the Weyl character $\chi_\lambda(z)$ \eqref{weyl-character} and $D(z)$ becomes the Laurent polynomial $\prod_{\alpha\in R_0}(1-z^\alpha)=\delta(z)\delta(z^{-1})$, where $\delta(z)=\sum_{w\in W_0}\det(w)\,z^{w\rho}$ denotes the Weyl denominator \eqref{weyl-denominator} and $\rho:=\rho(R_0)\in P$. The term labeled by $p$ on the right-hand side of \eqref{poisson} thus becomes
\begin{align*}
\frac{1}{|W_0|}\operatorname{CT}\Bigl[\sum_{w,w'\in W_0}\det(ww')\,z^{w(\lambda+\rho)-w'(\kappa+\rho)-\hat cp}\Bigr]& \\
=\frac{1}{|W_0|}\sum_{\substack{w,w'\in W_0\\ w(\lambda+\rho)-w'(\kappa+\rho)=\hat cp}}\!\!\!\det(ww').&
\end{align*}
For $\lambda,\kappa\in P_c$ the weights $\lambda+\rho$ and $\kappa+\rho$ lie in the interior of the alcove $A_{\hat c}$, since $\langle\lambda+\rho,\hat\theta\rangle\leq c+h-1<\hat c$ (Remark \ref{nodes:rmk}), and $A_{\hat c}$ is a fundamental domain for $W_0\ltimes\tau(\hat c\hat Q^\vee)$. Hence $w(\lambda+\rho)-\hat cp=w'(\kappa+\rho)$ forces $\lambda=\kappa$, $w=w'$ and $p=0$, so that only the term $p=0$ survives, and it equals $\delta_{\lambda,\kappa}$. One thus arrives at the orthogonality relation \eqref{character-orthogonality} for the Weyl characters. For $t\neq0$ the terms with $p\neq0$ no longer need to vanish, as $D(z)$ is then an infinite Laurent series; their evaluation in Sections \ref{sec4.3} and \ref{sec4.4} produces the passage from $W_{0,\lambda}(t)$ to $W_\lambda(t)$.
\end{remark}

\subsection{Graded Laurent series}\label{sec4.3}
By Proposition \ref{poisson:prp}, it remains to evaluate the terms with $p\neq 0$ on the right-hand side of \eqref{poisson}. To this end we grade Laurent series $f(z)=\sum_{\beta\in P} f_\beta z^\beta$ for a dominant $p\in\hat Q^\vee$ by the degree
\begin{equation*}
\deg_p f:=\sup\{\langle\beta,p\rangle\mid \beta\in P\ \text{with}\ f_\beta\neq0\} ,
\end{equation*}
so $\deg_p z^\beta=\langle\beta,p\rangle$. If $\deg_pf$ is finite, we denote by $f^{\mathrm{top}}_p$ the component of $f$ of degree $\deg_pf$:
\begin{equation*}
f^{\mathrm{top}}_p:=\sum_{\substack{\beta\in P\\ \langle\beta,p\rangle=\deg_p f}} f_\beta z^\beta .
\end{equation*}
Clearly $(f_1f_2)^{\mathrm{top}}_p=(f_1)^{\mathrm{top}}_p(f_2)^{\mathrm{top}}_p$ whenever both degrees are finite and the product of the top components is nonzero. 
Since the monomials of $M_\lambda$ lie in the convex hull of $W_0\lambda$ and $z^\lambda$ occurs with nonzero coefficient, one has for $\lambda\in P^+$:
\begin{equation}\label{degreeM}
\deg_pM_\lambda=\langle\lambda,p\rangle.
\end{equation}
Moreover, since $M_\kappa(z^{-1})=M_{\kappa^*}(z)$ by \eqref{M-dual}, and all monomials of $z^{\hat cp}$ have degree $\hat c\langle p,p\rangle$, one has
\begin{equation}\label{CT-graded}
\operatorname{CT}\bigl[M_\lambda(z)M_\kappa(z^{-1})D(z)E_p(z)\bigr]=[z^{\hat cp}]\bigl(M_\lambda(z)M_{\kappa^*}(z)D(z)A_p(z)\bigr),
\end{equation}
where $[z^\beta]f$ denotes the coefficient $f_\beta$. 

\begin{lemma}[Voronoi Bound]\label{voronoi:lem}
For all $x\in A_c$ and $p\in\hat Q^\vee\setminus\{0\}$:
\begin{equation}\label{voronoi}
\langle x,p\rangle\leq\frac{c}{2}\langle p,p\rangle
\end{equation}
(i.e. $\langle x,p^\vee\rangle\leq c$).
If moreover $p$ is dominant and equality holds, then $\langle p,\hat\theta\rangle=2$ and $\langle x,\hat\theta\rangle=c$.
\end{lemma}
\begin{proof}
By homogeneity we may assume $c=1$. Since $x$ is dominant, $\langle x,p\rangle\leq\langle x,p_+\rangle$ with $p_+$ the dominant element of $W_0p$, so it suffices to consider dominant $p$; we proceed by induction on $\langle p,p\rangle$ (which takes values in a discrete set). Let $p\in\hat Q^\vee\setminus\{0\}$ be dominant. Then $\langle p,\hat\theta\rangle=\sum_j\hat m_j\langle p,\hat\alpha_j\rangle$ with $\langle p,\hat\alpha_j\rangle\in\mathbb{Z}_{\geq0}$ (cf. \eqref{theta-hat-expansion}), and this sum equals $1$ only if $p$ is a fundamental coweight $\hat\omega_j^\vee$ with $\hat m_j=1$, i.e. a nonzero minuscule weight of $\hat R_0^\vee$, which does not belong to the root lattice $\hat Q^\vee$ of $\hat R_0^\vee$. Hence $\langle p,\hat\theta\rangle\geq 2$, i.e. $\langle p,\hat\theta^\vee\rangle\geq\langle\hat\theta^\vee,\hat\theta^\vee\rangle$. Put $p':=p-\hat\theta^\vee\in\hat Q^\vee$; then $\langle p',p'\rangle\leq\langle p,p\rangle-\langle\hat\theta^\vee,\hat\theta^\vee\rangle<\langle p,p\rangle$, and since $\langle x,\hat\theta^\vee\rangle\leq\frac12\langle\hat\theta^\vee,\hat\theta^\vee\rangle$ for $x\in A_1$, the induction hypothesis (applied to $p'$ if $p'\neq0$) gives
\begin{equation*}
\langle x,p\rangle=\langle x,p'\rangle+\langle x,\hat\theta^\vee\rangle\leq\tfrac12\langle p',p'\rangle+\tfrac12\langle\hat\theta^\vee,\hat\theta^\vee\rangle=\tfrac12\langle p,p\rangle-\langle p,\hat\theta^\vee\rangle+\langle\hat\theta^\vee,\hat\theta^\vee\rangle\leq\tfrac12\langle p,p\rangle .
\end{equation*}
Equality forces equality in both estimates, i.e. $\langle p,\hat\theta^\vee\rangle=\langle\hat\theta^\vee,\hat\theta^\vee\rangle$ and $\langle x,\hat\theta^\vee\rangle=\frac12\langle\hat\theta^\vee,\hat\theta^\vee\rangle$, which means $\langle p,\hat\theta\rangle=2$ and $\langle x,\hat\theta\rangle=1$.
\end{proof}
Since $|x-cq|^2-|x|^2=c^2\langle q,q\rangle-2c\langle x,q\rangle$, we learn from the lemma that $|x|\le|x-cq|$ for all $x\in A_c$ and $q\in\hat Q^\vee$, i.e. $A_c$ is contained in the Voronoi cell of $0$ for the lattice $c\hat Q^\vee$. For $p=\hat\theta^\vee$ the bound $\langle x,p^\vee\rangle\leq c$ is the defining inequality $\langle x,\hat\theta\rangle\leq c$ of $A_c$; the lemma thus states that this wall gives the strongest of all these constraints. Moreover, if $q\neq0$ is dominant and equality is attained (i.e. $x$ belongs to the common face of the cells of $0$ and $cq$), then $\langle q,\hat\theta\rangle=2$ and $x$ lies on the affine wall $a_0(x)=0$ of $A_c$.

\begin{corollary}[Equidistance Criterion]\label{voronoi:cor}
Let $\lambda\in P_c$ and $q\in\hat Q^\vee$. Then $\lambda-cq\in W_0\lambda$ iff $|\lambda-cq|=|\lambda|$.
\end{corollary}
\begin{proof}
The necessity is clear since $W_0$ acts by isometries. Conversely, assume $|\lambda-cq|=|\lambda|$ and put $\kappa:=\lambda-cq$. For $q'\in\hat Q^\vee$, the Voronoi bound gives $|\kappa-cq'|=|\lambda-c(q+q')|\geq|\lambda|=|\kappa|$, i.e. $\langle \kappa,q'\rangle\leq\frac c2\langle q',q'\rangle$, and the same holds for the dominant element $\kappa_+$ of $W_0\kappa$. With $q'=\hat\theta^\vee$ this says $\langle \kappa_+,\hat\theta\rangle\leq c$, so $\kappa_+\in A_c$. Since $\kappa_+\in W_0\kappa$ and $\kappa=\tau_{-cq}\lambda\in W\lambda$, and $A_c$ is a fundamental domain for $W$, we conclude that $\kappa_+=\lambda$, i.e. $\kappa\in W_0\lambda$.
\end{proof}

\begin{definition}[Touching Voronoi Cells]\label{S:def}
Let
\begin{subequations}
\begin{equation}
\mathcal{S}:=\{p\in\hat Q^\vee\mid p\ \text{dominant},\ \langle p,\hat\theta\rangle=2\}
\end{equation}
(by Lemma \ref{voronoi:lem}, $c\mathcal{S}$ contains the dominant centers $\neq 0$ of the Voronoi cells of $c\hat Q^\vee$ that intersect the cell of $0$), and for $p\in\mathcal{S}$ we denote by $F_p$ the part in $A_c$ of the intersection of the cells of $0$ and $cp$:
\begin{align}
F_p:={}&\{x\in A_c\mid |x|=|x-cp|\} \\
={}&\{x\in A_c\mid\langle x,p\rangle={\textstyle \frac c2}\langle p,p\rangle\} \nonumber \\
={}&\{x\in A_c\mid\langle x,p^\vee\rangle=c\} \subset \{x\in A_c\mid a_0(x)=0\}. \nonumber
\end{align}
\end{subequations}
\end{definition}

Upon writing a dominant $p\in\hat Q^\vee$ in the basis of fundamental coweights $p=\sum_jn_j\hat\omega_j^\vee$ with $n_j\in\mathbb{Z}_{\geq0}$, the condition $\langle p,\hat\theta\rangle=2$ reads as $\sum_jn_j\hat m_j=2$, i.e.
\begin{align}
\mathcal{S}={}& \{ 2\hat\omega_j^\vee\in \hat Q^\vee \mid \hat m_j=1\ (1\leq j\leq n) \} \\
&\cup  \{ \hat\omega_j^\vee\in \hat Q^\vee \mid \hat m_j=2\ (1\leq j\leq n) \} \nonumber \\
& \cup 
  \{ \hat\omega_j^\vee+ \hat\omega_k^\vee\in \hat Q^\vee \mid \hat m_j=\hat m_k=1\ (1\leq j<k\leq n) \} . \nonumber
\end{align}

\begin{lemma}[Self-Duality]\label{selfdual:lem}
Every $p\in\mathcal{S}$ satisfies $-w_0p=p$. Consequently $-w_0F_p=F_p$.
\end{lemma}
\begin{proof}
The involution $-w_0$ permutes the simple roots $\hat\alpha_j\mapsto\hat\alpha_{j^*}$ and the fundamental coweights $\hat\omega_j^\vee\mapsto\hat\omega_{j^*}^\vee$, with $\hat m_{j^*}=\hat m_j$. There is thus only something to prove when the diagram automorphism $j\mapsto j^*$ is nontrivial (i.e. when $-1\notin W_0$), which happens only for $\hat R_0$ of type $A_n$ ($n\geq2$), $D_{2k+1}$, or $E_6$. The nonzero classes of the group $\hat P^\vee/\hat Q^\vee$ (with $\hat P^\vee$ the coweight lattice of $\hat R_0$) are represented bijectively by the minuscule coweights $\hat\omega^\vee_j$ with $\hat m_j=1$, and since $W_0$ acts trivially on this group, $\hat\omega^\vee_{j^*}=-w_0\hat\omega_j^\vee\equiv-\hat\omega_j^\vee$ modulo $\hat Q^\vee$. If $p=2\hat\omega_j^\vee\in\hat Q^\vee$ with $\hat m_j=1$, then the class of $\hat\omega_j^\vee$ has order two, so $\hat\omega_{j^*}^\vee\equiv\hat\omega_j^\vee$ and $j^*=j$. If $p=\hat\omega_j^\vee+\hat\omega_k^\vee\in\hat Q^\vee$ with $\hat m_j=\hat m_k=1$, then $\hat\omega_k^\vee\equiv-\hat\omega_j^\vee\equiv\hat\omega_{j^*}^\vee$, so $k=j^*$ and $-w_0p=p$. Finally, let $p=\hat\omega_j^\vee\in\hat Q^\vee$ with $\hat m_j=2$. In type $A_n$ no $\hat m_j$ equals $2$, in type $D_{2k+1}$ the nodes with $\hat m_j=2$ are fixed by the diagram automorphism, and in type $E_6$ the two nodes with $\hat m_j=2$ that are exchanged by it carry fundamental coweights representing the two nontrivial classes of $\hat P^\vee/\hat Q^\vee\cong\mathbb{Z}/3$, so they do not belong to $\hat Q^\vee$; hence $j^*=j$ and $-w_0p=p$. The last assertion follows because $-w_0$ maps $A_c$ onto itself.
\end{proof}

For dominant $p\in\hat Q^\vee$, we will use the abbreviations
\begin{equation}\label{bp}
 d_\alpha:=\langle p,\hat\alpha\rangle\ (\alpha\in R_0) \quad\text{and}\quad  b_p:=\prod_{\substack{\alpha\in R_0^+\\ d_\alpha\geq1}}t_\alpha^{\,d_\alpha-1} .
\end{equation}

\begin{lemma}[Twisted Weight Function]\label{twisted:lem}
For $p\in\hat Q^\vee$ dominant, one has
\begin{subequations}
\begin{equation}
\deg_p\bigl(D(z)A_p(z)\bigr)=h\langle p,p\rangle
\end{equation}
and (cf. \eqref{levi-R}, \eqref{levi-W} and \eqref{levi-functions})
\begin{equation}\label{twisted-top}
\bigl(D(z)A_p(z)\bigr)^{\mathrm{top}}_p=b_p\,z^{hp}\,D_{L_p}(z),
\end{equation}
\end{subequations}
with $b_p$ as in \eqref{bp}.
\end{lemma}
\begin{proof}
One has $D(z)A_p(z)=\prod_{\alpha\in R_0^+}\phi_\alpha(z)$ with
\begin{equation*}
\phi_\alpha(z):=(1-z^\alpha)(1-z^{-\alpha})(1-t_\alpha z^\alpha)^{d_\alpha-1}(1-t_\alpha z^{-\alpha})^{-d_\alpha-1}
\end{equation*}
and $d_\alpha=\langle p,\hat\alpha\rangle\geq0$. If $d_\alpha=0$, all monomials of $\phi_\alpha$ satisfy $\deg_p=0$, and these factors multiply to $D_{L_p}(z)$. If $d_\alpha\geq1$, then $(1-z^\alpha)(1-t_\alpha z^\alpha)^{d_\alpha-1}$ is a polynomial of degree $d_\alpha$ in $z^\alpha$ (hence of degree $d_\alpha\langle\alpha,p\rangle$ with respect to $\deg_p$) with leading coefficient $(-1)^{d_\alpha}t_\alpha^{d_\alpha-1}$, while the expansion of $(1-z^{-\alpha})(1-t_\alpha z^{-\alpha})^{-d_\alpha-1}$ in powers of $z^{-\alpha}$ is $1$ plus terms of negative degree. Hence $(\phi_\alpha)^{\mathrm{top}}_p=(-1)^{d_\alpha}t_\alpha^{d_\alpha-1}z^{d_\alpha\alpha}$. Multiplying, the top degree is seen to be equal to $\sum_{\alpha\in R_0^+}d_\alpha\langle\alpha,p\rangle=h\langle p,p\rangle$, while the top monomial stemming from these factors becomes $z^{\sum_\alpha d_\alpha\alpha}=z^{hp}$ (Lemma \ref{lattices:lem} (ii)). Notice that the overall sign cancels out,
since $(-1)^{\langle p,2\rho(\hat R_0)\rangle}=1$ because $\rho(\hat R_0)\in\hat P$ and $p\in\hat Q^\vee=\hat P^*$, whence the leading coefficient collects into $b_p$.
\end{proof}

\begin{lemma}[Levi Branching]\label{branching:lem}
Let $p,\lambda\in P^+$. Then
\begin{equation}\label{branching}
\bigl(M_\lambda(z)\bigr)^{\mathrm{top}}_p=\frac{W_{0,\lambda}(t)}{W_{L_p,\lambda}(t)}\,M^{L_p}_\lambda(z),\quad\text{with}\ W_{L_p,\lambda}=W_{L_p}\cap W_{0,\lambda}
\end{equation}
(cf. Lemma \ref{macdonald-ct:lem}).
\end{lemma}
\begin{proof}
\emph{Top-degree part of} $M_\lambda(z)$.
For a root $\alpha\in R_0$ we write
\begin{equation*}
c_\alpha(z):=(1-t_\alpha z^{-\alpha})/(1-z^{-\alpha}). 
\end{equation*}
Then $C(z)=\prod_{\alpha\in R_0^+}c_\alpha(z)$ and $C_L(z)=\prod_{\alpha\in R_L^+}c_\alpha(z)$, while
\begin{equation*}
M_\lambda(z)=\sum_{w\in W_0}z^{w\lambda}\prod_{\alpha\in R_0^+}c_{w\alpha}(z).
\end{equation*}
For real $s>1$ let $s^pz$ denote the point with $(s^pz)^\beta:=s^{\langle\beta,p\rangle}z^\beta$ ($\beta\in P$). Since $M_\lambda$ is a Laurent polynomial of degree $\deg_pM_\lambda=\langle\lambda,p\rangle$,
for fixed generic $z$:
\begin{equation*}
\lim_{s\to+\infty}s^{-\langle\lambda,p\rangle}M_\lambda(s^pz)=(M_\lambda)^{\mathrm{top}}_p(z).
\end{equation*}
In each term, $c_{w\alpha}(s^pz)\to1$ if $\langle w\alpha,p\rangle>0$, $c_{w\alpha}(s^pz)\to t_\alpha$ if $\langle w\alpha,p\rangle<0$, and $c_{w\alpha}(z)$ is unchanged if $\langle w\alpha,p\rangle=0$, while $s^{\langle w\lambda-\lambda,p\rangle}\to0$ unless $\langle w\lambda,p\rangle=\langle\lambda,p\rangle$. Hence
\begin{equation}\label{toplimit}
\bigl(M_\lambda\bigr)^{\mathrm{top}}_p(z)=\sum_{\substack{w\in W_0\\ \langle w\lambda,p\rangle=\langle\lambda,p\rangle}}z^{w\lambda}\Bigl(\prod_{\substack{\alpha\in R_0^+\\ \langle w\alpha,p\rangle<0}}t_\alpha\Bigr)\prod_{\substack{\alpha\in R_0^+\\ \langle w\alpha,p\rangle=0}}c_{w\alpha}(z)
\end{equation}
(as an identity between Laurent polynomials in $z=e^{\mathrm{i}\xi}$).

\emph{Parabolic subgroup:} $\{w\in W_0\mid \langle w\lambda,p\rangle=\langle\lambda,p\rangle\}=W_{L_p}W_{0,\lambda}$.
Suppose $\langle w\lambda,p\rangle=\langle\lambda,p\rangle$ and put $q:=w^{-1}p$. Then $p-q$ is a nonnegative combination of positive roots with $\langle\lambda,p-q\rangle=0$; since $\lambda$ is dominant, the roots in question are orthogonal to $\lambda$, so $p-q$ lies in the span of $R_{0,\lambda}$. Choose $v\in W_{0,\lambda}$ such that $q':=vq$ is $R_{0,\lambda}$-dominant. Then $p-q'$ is again a nonnegative combination of simple roots of $R_{0,\lambda}$, whence $0\leq\langle q',p-q'\rangle=\langle q',p\rangle-\langle q',q'\rangle\leq 0$ (Cauchy--Schwarz, as $|q'|=|p|$), so $q'=p$. We thus conclude that $w\in W_{L_p}W_{0,\lambda}$; conversely every such $w$ satisfies $\langle w\lambda,p\rangle=\langle\lambda,p\rangle$.

\emph{Evaluation of} $\bigl(M_\lambda(z)\bigr)^{\mathrm{top}}_p$. Write $w=uv$ with $u\in W_L$ and $v\in W_{0,\lambda}$; each $w$ arises from exactly $|W_{L,\lambda}|$ such pairs. Since $u$ fixes $p$, one has $\langle w\alpha,p\rangle=\langle v\alpha,p\rangle$, and as $p$ is dominant a root $\beta\in vR_0^+$ with $\langle\beta,p\rangle<0$ is negative and not in $R_L$, while $\{\beta\in vR_0^+\mid\langle\beta,p\rangle=0\}=vR_0^+\cap R_L$. Hence the products in \eqref{toplimit} become
\begin{equation}\label{tv1}
\prod_{\substack{\alpha\in R_0^+\\ \langle w\alpha,p\rangle<0}}t_\alpha
=\prod_{\substack{\beta\in vR_0^+\cap R_0^-\\ \beta\not\in R_L}}t_\beta \quad\text{and}\quad  
\prod_{\substack{\alpha\in R_0^+\\ \langle w\alpha,p\rangle=0}}c_{w\alpha}(z)=  \prod_{\beta \in vR_0^+\cap R_L }c_{u \beta }(z) .
\end{equation}
Factor $v=v_2v_1$ with $v_2\in W_{L,\lambda}$ and $v_1\in W_{0,\lambda}^{\min}$ the element of minimal length in the coset $W_{L,\lambda}v$, where $W_{0,\lambda}^{\min}\subset W_{0,\lambda}$ denotes the set of minimal length representatives of the cosets in $W_{L,\lambda}\backslash W_{0,\lambda}$. The key observation is that $v_1^{-1}R_L^+\subset R_0^+$. Indeed, if $\gamma\in R_L^+$ with $v_1^{-1}\gamma\in R_0^-$, then $\langle\gamma,\lambda\rangle=\langle v_1^{-1}\gamma,\lambda\rangle\leq0$ (as $v_1$ fixes the dominant weight $\lambda$), so $\langle\gamma,\lambda\rangle=0$. Thus $\gamma$ is a positive root of the root system $R_L\cap R_{0,\lambda}$ of $W_{L,\lambda}$, which contradicts the fact that $v_1^{-1}$ maps these positive roots into $R_0^+$ by the minimality of $v_1$. Hence $v_1R_0^+\cap R_L=R_L^+$, and since $v_2\in W_L$ preserves $R_L$, we get $vR_0^+\cap R_L=v_2R_L^+$. Similarly, since $v_2$ permutes $R_0^-\setminus R_L$, the roots $\beta\in vR_0^+\cap R_0^-$ outside $R_L$ are of the form $\beta=v_2v_1\alpha$ with $\alpha\in R_0^+$ and $v_1\alpha\in R_0^-$ (recall that $v_1\alpha\not\in R_L^-$ by the key observation) and $t_\beta=t_\alpha$. Hence the products \eqref{tv1} are equal to
\begin{equation*}
\prod_{\substack{\alpha\in R_0^+\\ v_1\alpha\in R_0^-}}t_\alpha=t_{v_1}\quad\text{and}\quad
\prod_{\beta\in R_L^+}c_{uv_2\beta}(z),
\end{equation*}
respectively.
In conclusion, we find that \eqref{toplimit} can be rewritten as
\begin{align*}
\bigl(M_\lambda\bigr)^{\mathrm{top}}_p(z)&=\frac{1}{|W_{L,\lambda}|}\sum_{v_1\in W_{0,\lambda}^{\min}}t_{v_1}\sum_{v_2\in W_{L,\lambda}}\sum_{u\in W_L}z^{uv_2\lambda}\prod_{\beta\in R_L^+}c_{uv_2\beta}(z)\\
&=\frac{W_{0,\lambda}(t)}{W_{L,\lambda}(t)}M^L_\lambda(z),
\end{align*}
where we used that $z^{w\lambda}=z^{uv_2\lambda}$,
$\sum_{v_1\in W_{0,\lambda}^{\min}}t_{v_1}=W_{0,\lambda}(t)/W_{L,\lambda}(t)$, and that---upon replacing $u$ by $uv_2^{-1}$---each inner sum over $u$ equals $M^L_\lambda(z)$.
\end{proof}

\subsection{Collecting surviving terms}\label{sec4.4}
By virtue of the covariance in \eqref{Ep-props} and the $W_0$-invariance of $M_\lambda(z)M_\kappa(z^{-1})D(z)$ and of $\operatorname{CT}$, the terms on the right-hand side of \eqref{poisson} are constant along $W_0$-orbits in $\hat Q^\vee$. Since each such orbit contains a unique dominant element $p$, whose stabilizer in $W_0$ is $W_{L_p}$ \eqref{levi-W}, Proposition \ref{poisson:prp} can thus be rewritten as
\begin{align}
\sum_{\mu\in\hat P_c} & M_\lambda(\xi^{(c)}_\mu)\overline{M_\kappa(\xi^{(c)}_\mu)}\,\Delta_c(\xi^{(c)}_\mu)=\delta_{\lambda,\kappa}W_{0,\lambda}(t) \nonumber\\
&+\sum_{\substack{p\in\hat Q^\vee\setminus\{0\}\\ p\ \text{dominant}}}\frac{1}{|W_{L_p}|}\operatorname{CT}\bigl[M_\lambda(z)M_\kappa(z^{-1})D(z)E_p(z)\bigr].  \label{poisson-dominant}
\end{align}
The following lemma reveals that only finitely many of these orbits contribute.

\begin{lemma}[Surviving Terms]\label{surviving:lem}
Let $\lambda,\kappa\in P_c$ and let $p\in\hat Q^\vee\setminus\{0\}$ be dominant. If $\operatorname{CT}\bigl[M_\lambda(z)M_\kappa(z^{-1})D(z)E_p(z)\bigr]\neq 0$, then $p\in\mathcal{S}$ and $\lambda,\kappa\in F_p$. Moreover, in this situation
\begin{equation}\label{surviving}
\operatorname{CT}\bigl[M_\lambda(z)M_\kappa(z^{-1})D(z)E_p(z)\bigr]=b_p\,[z^{cp}]\Bigl(\bigl(M_\lambda\bigr)^{\mathrm{top}}_p\bigl(M_{\kappa^*}\bigr)^{\mathrm{top}}_pD_{L_p}(z)\Bigr).
\end{equation}
\end{lemma}
\begin{proof}
By \eqref{CT-graded}, the constant term in question is the coefficient of $z^{\hat cp}$, a monomial of degree $\hat c\langle p,p\rangle$, in $M_\lambda M_{\kappa^*}DA_p$, whose degree is at most $\langle\lambda,p\rangle+\langle\kappa^*,p\rangle+h\langle p,p\rangle$ (Lemma \ref{twisted:lem}). A nonzero coefficient thus requires $c\langle p,p\rangle\leq\langle\lambda,p\rangle+\langle\kappa^*,p\rangle$, whereas the first part of Lemma \ref{voronoi:lem} gives $\langle\lambda,p\rangle\leq\frac c2\langle p,p\rangle$ and $\langle\kappa^*,p\rangle\leq\frac c2\langle p,p\rangle$. Hence both inequalities must be equalities, i.e. $p\in\mathcal{S}$ and $\lambda,\kappa^*\in F_p$ (by the second part of Lemma \ref{voronoi:lem}), so $\lambda,\kappa\in F_p$ (by Lemma \ref{selfdual:lem}). The upshot is that only the product of the top components of the factors
in $M_\lambda M_{\kappa^*}DA_p$ reaches the degree $\hat c\langle p,p\rangle$, so \eqref{surviving} follows by \eqref{twisted-top}.
\end{proof}

For $p\in\mathcal{S}$, let $w_{L_p}$ denote the longest element of $W_{L_p}$ and define the affine map
\begin{equation}\label{Tp}
T_p:=\tau_{cp}\circ w_{L_p}w_0\in W,\qquad T_p(y)=w_{L_p}w_0y+cp .
\end{equation}
Since $w_0p=-p$ (Lemma \ref{selfdual:lem}), $w_0$ normalizes $W_{L_p}$, so $w_{L_p}$ and $w_0$ commute and $T_p^2=1$. Moreover, its weight is $t_{T_p}=b_p$ \eqref{bp}, as will be shown in Lemma \ref{dc:lem}.

\begin{lemma}[Fixed Points of $T_p$]\label{fix:lem}
Let $p\in\mathcal{S}$ and $\lambda\in P_c\cap F_p$. Then $T_p\lambda=\lambda$.
\end{lemma}
\begin{proof}
The proof subdivides naturally into four parts.

(i) \emph{The $W_L$-average of $\hat\theta$ equals $p^\vee=2p/\langle p,p\rangle$.} Write $p=\sum_{j\in J}n_j\hat\omega_j^\vee$ with $n_j>0$ ($j\in J$). The fixed point set of $W_L$ is $\operatorname{Span}\{\hat\omega_j^\vee\mid j\in J\}$, and the $W_L$-average of $\hat\theta$ is its orthogonal projection $\pi(\hat\theta)$ onto this subspace. If $J=\{j\}$, then $\pi(\hat\theta)=\hat m_j\hat\omega_j^\vee/|\hat\omega_j^\vee|^2$ and $p^\vee=2\hat\omega_j^\vee/(n_j|\hat\omega_j^\vee|^2)$, which agree because $n_j\hat m_j=2$. If $J=\{j,k\}$, then $k=j^*$ (proof of Lemma \ref{selfdual:lem}), so $|\hat\omega_j^\vee|=|\hat\omega_k^\vee|$. Both $\pi(\hat\theta)$ and $p^\vee$ lie in $\operatorname{Span}\{\hat\omega_j^\vee,\hat\omega_k^\vee\}$ and have inner product $1=\hat m_j=\hat m_k$ with $\hat\omega_j^\vee$ and with $\hat\omega_k^\vee$, hence they coincide.

(ii) \emph{For $x\in F_p$ and $u\in W_L$: $\langle x,u\hat\theta\rangle=c$.} Indeed, $\hat\theta-u\hat\theta$ is a nonnegative combination of positive roots of $\hat R_0$, so $\langle x,u\hat\theta\rangle\leq\langle x,\hat\theta\rangle\leq c$ for $x\in A_c$, whereas the average over $u\in W_L$ equals $\langle x,p^\vee\rangle=c$ by (i).

(iii) \emph{$T_p\lambda\in A_c$.} Let $\alpha_j$ be a simple root. If $\alpha_j\in R_L$, then $\langle T_p\lambda,\alpha_j\rangle=\langle w_Lw_0\lambda,\alpha_j\rangle=\langle\lambda,w_0w_L\alpha_j\rangle\geq0$, because $w_L\alpha_j\in R_L^-$ and $w_0R_L^-=R_L^+$. If $\alpha_j\notin R_L$, then $\gamma:=w_L\alpha_j$ is a positive root of the same length as $\alpha_j$ (positive because $\langle\gamma,p\rangle=\langle\alpha_j,p\rangle>0$), and $\langle w_Lw_0\lambda,\alpha_j\rangle=-\langle\lambda^*,\gamma\rangle\geq-c/u_\gamma$ because $\lambda^*\in A_c$. Since $\langle p,\hat\alpha_j\rangle\geq1$, one has $\langle p,\alpha_j\rangle\geq1/u_{\alpha_j}=1/u_\gamma$, whence $\langle T_p\lambda,\alpha_j\rangle\geq c(\langle p,\alpha_j\rangle-1/u_\gamma)\geq0$. For the remaining wall, $w_L\hat\theta$ is a positive root of $\hat R_0$ (it pairs positively with $p$), so $w_0w_L\hat\theta=-(-w_0)(w_L\hat\theta)$ and
\begin{equation*}
\langle T_p\lambda,\hat\theta\rangle=\langle\lambda,w_0w_L\hat\theta\rangle+c\langle p,\hat\theta\rangle=2c-\langle\lambda^*,w_L\hat\theta\rangle=c ,
\end{equation*}
by (ii) applied to $x=\lambda^*\in F_p$ (Lemma \ref{selfdual:lem}).

(iv) Since $T_p\in W$ and $A_c$ is a fundamental domain for $W$, we conclude that $T_p\lambda\in A_c\cap W\lambda=\{\lambda\}$.
\end{proof}

\begin{proposition}[Evaluation of the Surviving Terms]\label{evaluation:prp}
Let $\lambda,\kappa\in P_c$ and $p\in\mathcal{S}$. Then
\begin{equation}\label{evaluation}
\frac{1}{|W_{L_p}|}\operatorname{CT}\bigl[M_\lambda(z)M_\kappa(z^{-1})D(z)E_p(z)\bigr]=\delta_{\lambda,\kappa}\,\mathbf{1}_{F_p}(\lambda)\,b_p\,\frac{W_{0,\lambda}(t)^2}{W_{L_p,\lambda}(t)},
\end{equation}
where $\mathbf{1}_{F_p}$ denotes the indicator function of $F_p$.
\end{proposition}
\begin{proof}
By Lemma \ref{surviving:lem} the left-hand side vanishes unless $\lambda,\kappa\in F_p$, in which case it equals, by \eqref{surviving} and Lemma \ref{branching:lem} (applied to $\lambda$ and to $\kappa^*$):
\begin{subequations}
\begin{equation}\label{RHSa}
\frac{b_p}{|W_L|}\,\frac{W_{0,\lambda}(t)}{W_{L,\lambda}(t)}\,\frac{W_{0,\kappa^*}(t)}{W_{L,\kappa^*}(t)}\,[z^{cp}]\bigl(M^L_\lambda(z)M^L_{\kappa^*}(z)D_L(z)\bigr)
\end{equation}
(with $L=L_p$). By the analog of \eqref{M-dual} for the Levi subsystem $R_L$ (whose derivation only uses that $w_L$ maps $R_L^+$ onto $R_L^-$, so that it applies also when $R_L$ is reducible), one has $M^L_{\kappa^*}(z)=M^L_{-w_L\kappa^*}(z^{-1})$. Since $z^{-cp}$ is $W_L$-invariant, it follows that $z^{-cp}M^L_{\kappa^*}(z)=M^L_\nu(z^{-1})$ with
\begin{equation*}
\nu:=-w_L\kappa^*+cp=w_Lw_0\kappa+cp=T_p\kappa .
\end{equation*}
The weight $\nu$ is $L$-dominant, since in fact $\nu=T_p\kappa=\kappa$ by Lemma \ref{fix:lem}. Hence, one has in view of Lemma \ref{macdonald-ct:lem}:
\begin{equation}\label{RHSb}
[z^{cp}]\bigl(M^L_\lambda M^L_{\kappa^*}D_L\bigr)=\operatorname{CT}\bigl[M^L_\lambda(z)M^L_{T_p\kappa}(z^{-1})D_L(z)\bigr]=|W_L|\,\delta_{\lambda,\kappa}\,W_{L,\lambda}(t)
\end{equation}
\end{subequations}
(where we used that $\delta_{\lambda,T_p\kappa}=\delta_{\lambda,\kappa}$ by Lemma \ref{fix:lem}). Upon combining \eqref{RHSa} and \eqref{RHSb}, the proposition follows
because
$W_{0,\kappa^*}(t)=W_{0,\kappa}(t)$, while $W_{L,\lambda^*}=w_0W_{L,\lambda}w_0$ has the same Poincar\'e series as $W_{L,\lambda}$.
\end{proof}

With the aid of Lemma \ref{surviving:lem} and Proposition \ref{evaluation:prp}, the dominant Poisson summation expansion \eqref{poisson-dominant} is evaluated as follows.

\begin{proposition}[Reduction to an Identity of Poincar\'e Series]\label{reduction:prp}
For $\lambda,\kappa\in P_c$:
\begin{equation}\label{reduction}
\sum_{\mu\in\hat P_c}M_\lambda(\xi^{(c)}_\mu)\overline{M_\kappa(\xi^{(c)}_\mu)}\,\Delta_c(\xi^{(c)}_\mu)=\delta_{\lambda,\kappa}\Bigl(W_{0,\lambda}(t)+\sum_{p\in\mathcal{S}:\ \lambda\in F_p}b_p\,\frac{W_{0,\lambda}(t)^2}{W_{L_p,\lambda}(t)}\Bigr)
\end{equation}
(with $b_p$ as in \eqref{bp}).
\end{proposition}
\begin{proof}
In the sum on the right-hand side of \eqref{poisson-dominant}, the terms with $p\not\in\mathcal{S}$ vanish by Lemma \ref{surviving:lem}, while the terms with $p\in\mathcal{S}$ are given by Proposition \ref{evaluation:prp}.
\end{proof}

If $\langle\lambda,\hat\theta\rangle<c$, then no $p\in\mathcal{S}$ contributes to \eqref{reduction} (as $F_p$ lies in the wall $\langle x,\hat\theta\rangle=c$), and $W_\lambda=W_{0,\lambda}$ (as the affine simple reflection in the wall $\langle x,\hat\theta\rangle=c$ does not fix $\lambda$), so Theorem \ref{finite-orthogonality:thm} holds for such $\lambda$. It remains to identify the right-hand side of \eqref{reduction} with $W_\lambda(t)$ for $\lambda$ on the wall $\langle\lambda,\hat\theta\rangle=c$. This is achieved by the following two lemmas, the first of which
adapts a standard formula for the length function, cf. \cite[(2.4.1)]{mac:affine}, to the multiplicative length function (for convenience, we include a proof in the present normalization of the affine roots), while the second gives the double coset decomposition of $W_\lambda$ with respect to $W_{0,\lambda}$, with explicit minimal length representatives.

\begin{lemma}[Multiplicative Length Function]\label{length:lem}
For $q\in\hat Q^\vee$ and $w'\in W_0$, the length and the multiplicative length function of $w=\tau_{cq}w'\in W$ are given by
\begin{equation}\label{length}
\ell(w)=\sum_{\alpha\in R_0^+}\bigl|\langle q,\hat\alpha\rangle-\epsilon_\alpha\bigr|\qquad\text{and}\qquad t_w=\prod_{\alpha\in R_0^+}t_\alpha^{\,|\langle q,\hat\alpha\rangle-\epsilon_\alpha|},
\end{equation}
where $\epsilon_\alpha:=1$ if $(w')^{-1}\alpha\in R_0^-$ and $\epsilon_\alpha:=0$ otherwise.
\end{lemma}
\begin{proof}
The reflection hyperplanes of $W$ are the zero sets of the affine functions $a_{\alpha,r}(x):=\langle x,\hat\alpha\rangle+rc$ ($\alpha\in R_0$, $r\in\mathbb{Z}$), which are positive multiples of the affine roots of $R$ \eqref{R}, and $a_{\alpha,r}$ is positive on the interior of $A_c$ iff $r>0$, or $r=0$ and $\alpha\in R_0^+$. The length $\ell(w)$ is the number of hyperplanes separating the interiors of $A_c$ and $wA_c$, i.e. the number of such positive $a_{\alpha,r}$ with $a_{\alpha,r}\circ w<0$ on $A_c$, and $t_w$ is the product of the corresponding $t_\alpha$. Now $(a_{\alpha,r}\circ w)(x)=\langle x,(w')^{-1}\hat\alpha\rangle+c(r+k)$ with $k:=\langle q,\hat\alpha\rangle\in\mathbb{Z}$, which is negative on the interior of $A_c$ iff $r+k<0$, or $r+k=0$ and $(w')^{-1}\alpha\in R_0^-$. For fixed $\alpha\in R_0^+$, counting the positive affine functions with gradient $\hat\alpha$ ($r\geq0$) and with gradient $-\hat\alpha$ ($r\geq1$) that satisfy this condition gives $k-\epsilon_\alpha$ if $k\geq1$, $\epsilon_\alpha$ if $k=0$, and $-k+\epsilon_\alpha$ if $k\leq-1$; in all cases this is $|k-\epsilon_\alpha|$.
\end{proof}

\begin{lemma}[Double Cosets]\label{dc:lem}
Let $\lambda\in P_c$ with $\langle\lambda,\hat\theta\rangle=c$. Then
\begin{equation}\label{dc}
W_\lambda=W_{0,\lambda}\ \sqcup\bigsqcup_{p\in\mathcal{S}:\ \lambda\in F_p}W_{0,\lambda}\,T_p\,W_{0,\lambda}\qquad\text{(disjoint union)},
\end{equation}
where $T_p$ \eqref{Tp} is the unique element of minimal length in its double coset, $t_{T_p}=b_p$, and $W_{0,\lambda}\cap T_pW_{0,\lambda}T_p=W_{L_p}\cap W_{0,\lambda}$.
\end{lemma}
\begin{proof}
\emph{Double cosets.} Since $W_{0,\lambda}$ is the stabilizer of $0$ in $W_\lambda$, the map $g\mapsto g(0)$ identifies $W_\lambda/W_{0,\lambda}$ with the orbit $W_\lambda(0)=\{cq\mid q\in\hat Q^\vee,\ \lambda-cq\in W_0\lambda\}$ (an element $\tau_{cq}w\in W$ fixes $\lambda$ iff $w\lambda=\lambda-cq$), and the $W_{0,\lambda}$-double cosets in $W_\lambda$ with the $W_{0,\lambda}$-orbits in this set. By Corollary \ref{voronoi:cor}, $W_\lambda(0)=c\{q\in\hat Q^\vee\mid|\lambda-cq|=|\lambda|\}=c\{q\in\hat Q^\vee\mid\langle\lambda,q\rangle=\frac c2\langle q,q\rangle\}$. Let $q\neq0$ belong to this set and let $q_+$ be the dominant element of $W_0q$. Then $\frac c2\langle q,q\rangle=\langle\lambda,q\rangle\leq\langle\lambda,q_+\rangle\leq\frac c2\langle q_+,q_+\rangle$ (Lemma \ref{voronoi:lem}) forces equalities, so $q_+\in\mathcal{S}$, $\lambda\in F_{q_+}$, and $q\in W_{0,\lambda}q_+$ (by the parabolic subgroup argument in the proof of Lemma \ref{branching:lem}, $\langle\lambda,wq_+\rangle=\langle\lambda,q_+\rangle$ iff $w\in W_{0,\lambda}W_{L_{q_+}}$). Hence the nontrivial double cosets are in bijection with $\{p\in\mathcal{S}\mid\lambda\in F_p\}$, the double coset of $p$ consisting of the $g\in W_\lambda$ with $g(0)\in cW_{0,\lambda}p$. By Lemma \ref{fix:lem}, $T_p\in W_\lambda$, and $T_p(0)=cp$, so $T_p$ belongs to the double coset of $p$.

\emph{Minimality and weight.} Every element of the double coset associated with $p$ is of the form $w=\tau_{cq}w'$ with $q\in W_0p$. By Lemma \ref{length:lem} and the inequality $|k-\epsilon|\geq(|k|-1)_+$ for $\epsilon\in\{0,1\}$,
\begin{equation*}
\ell(w)\geq\sum_{\alpha\in R_0^+}\bigl(|\langle q,\hat\alpha\rangle|-1\bigr)_+=\sum_{\alpha\in R_0^+}\bigl(\langle p,\hat\alpha\rangle-1\bigr)_+ ,
\end{equation*}
the middle sum being $W_0$-invariant in $q$. Equality requires for all $\alpha\in R_0^+$ that $\langle q,\hat\alpha\rangle\geq0$, that $(w')^{-1}\alpha\in R_0^-$ if $\langle q,\hat\alpha\rangle\geq1$, and that $(w')^{-1}\alpha\in R_0^+$ if $\langle q,\hat\alpha\rangle=0$. Thus $q$ is dominant, i.e. $q=p$, and $(w')^{-1}$ inverts precisely the positive roots outside $R_L$, which characterizes $w'=w_{L}w_0$. Hence $T_p$ is the unique element of minimal length in its double coset, and by Lemma \ref{length:lem} we get $t_{T_p}=\prod_{\alpha\in R_0^+,\,d_\alpha\geq1}t_\alpha^{d_\alpha-1}=b_p$.

\emph{Intersection.} Since $T_p^2=1$, $T_pW_{0,\lambda}T_p$ is the stabilizer in $W_\lambda$ of $T_p(0)=cp$, so $W_{0,\lambda}\cap T_pW_{0,\lambda}T_p=\{w\in W_0\mid w\lambda=\lambda,\ wp=p\}=W_{L_p}\cap W_{0,\lambda}$.
\end{proof}

With Lemmas \ref{length:lem} and \ref{dc:lem} at hand, we are in the position to complete the proof of Theorem \ref{finite-orthogonality:thm} by means of the Kilmoyer--Solomon double coset decomposition \cite[Section 2.1]{gec:characters}: if $G$ is a finite Coxeter group with a length multiplicative function $t$, $G_J\subset G$ a standard parabolic subgroup, and $g$ the unique element of minimal length in the double coset $G_JgG_J$, then $G_{J'}:=G_J\cap g^{-1}G_Jg$ is a standard parabolic subgroup of $G_J$ \cite[Theorem 2.1.12]{gec:characters}, and every $w\in G_JgG_J$ can be written uniquely as $w=ugv$ with $u\in G_J$ and $v$ a minimal length representative of a coset in $G_{J'}\backslash G_J$, such that $\ell(w)=\ell(u)+\ell(g)+\ell(v)$ (Mackey decomposition \cite[Lemma 2.1.9]{gec:characters}). Consequently
\begin{equation}\label{kilmoyer-solomon}
\sum_{w\in G_JgG_J}t_w=t_g\,\frac{G_J(t)^2}{G_{J'}(t)} .
\end{equation}

\begin{proof}[Proof of Theorem \ref{finite-orthogonality:thm}]
In view of Proposition \ref{reduction:prp} and the discussion following it, it remains to show that for $\lambda\in P_c$ with $\langle\lambda,\hat\theta\rangle=c$
\begin{equation}\label{poincare-identity}
W_\lambda(t)=W_{0,\lambda}(t)+\sum_{p\in\mathcal{S}:\ \lambda\in F_p}b_p\,\frac{W_{0,\lambda}(t)^2}{W_{L_p,\lambda}(t)} .
\end{equation}
The stabilizer $W_\lambda$ is the finite Coxeter group generated by the simple reflections of $W$ fixing $\lambda$ (a standard parabolic subgroup of $W$), $W_{0,\lambda}$ is a standard parabolic subgroup of $W_\lambda$, and lengths and the weights $t_w$ in $W_\lambda$ are those of $W$. Summing $t_w$ over the decomposition \eqref{dc} and applying \eqref{kilmoyer-solomon} to each nontrivial double coset (with $G=W_\lambda$, $G_J=W_{0,\lambda}$, $g=T_p$, and $G_{J'}=W_{L_p}\cap W_{0,\lambda}$ by Lemma \ref{dc:lem}) yields \eqref{poincare-identity}.
\end{proof}

\section{Continuum limit: proof of Theorem \ref{orthogonality:thm}}\label{sec5}
In this section we deduce the orthogonality relation for the Bethe Ansatz eigenfunctions of the repulsive Robin Laplacian in Theorem \ref{orthogonality:thm} from the dual affine orthogonality relation for the Macdonald spherical functions in Corollary \ref{dual-orthogonality:cor}, by means of a continuum limit $c\to\infty$, cf. \cite[Section 6]{die:diagonalization} and \cite[Section 4.3]{die:finite-dimensional} for the corresponding limit of the orthogonality and of the (then conjectured) norm formula in the case of type $A$.

Throughout this section we apply the results of Sections \ref{sec3} and \ref{sec4} with $R_0$ replaced by $R_0^\vee$ and with the admissible pair $(R_0^\vee,(R_0^\vee)^\vee)=(R_0^\vee,R_0)$ (i.e. with $R=S(R_0)$, cf. Remark \ref{kac:rem}). The positive roots of $R_0^\vee$ are thus $\alpha^\vee$ ($\alpha\in R_0^+$) with $\widehat{\alpha^\vee}=\alpha$, and one has $P_c=P^\vee\cap A_c$ with $A_c=c\bar A$, $\hat P=P$, $\hat P_c=\{\mu\in P^+\mid\langle\mu,\vartheta^\vee\rangle\leq c\}$, $\rho(\hat R_0)=\rho(R_0)$ and $\operatorname{Ind}(R_0^\vee,R_0)=|P^\vee/Q^\vee|=|P/Q|$. Given the Robin parameters $g_\alpha>0$ ($\alpha\in R_0$) of Section \ref{sec2}, we couple the parameters of the Macdonald spherical functions to the level by
\begin{equation}\label{t-coupling}
t_{\alpha^\vee}=t_{\alpha^\vee}^{(c)}:=e^{-g_\alpha/c}\qquad(\alpha\in R_0).
\end{equation}
Explicitly, the $c$-function \eqref{msf-decomposition}, the critical equation \eqref{critical-c} for the nodes $\xi^{(c)}_\mu$ ($\mu\in\hat P_c$), and the Hessian \eqref{hessian-c} then read
\begin{subequations}
\begin{align}
C(\xi)&=\prod_{\alpha\in R_0^+}\frac{1-t_{\alpha^\vee}e^{-\mathrm{i}\langle\xi,\alpha^\vee\rangle}}{1-e^{-\mathrm{i}\langle\xi,\alpha^\vee\rangle}},\label{C-dual}\\
c\,\xi+\sum_{\alpha\in R_0^+}&v_{\alpha^\vee}\bigl(\langle\xi,\alpha^\vee\rangle\bigr)\alpha=2\pi\bigl(\rho(R_0)+\mu\bigr),\label{critical-dual}\\
H^{(c)}(\xi)\eta&=c\,\eta+\sum_{\alpha\in R_0^+}\frac{(1-t_{\alpha^\vee}^2)\langle\eta,\alpha^\vee\rangle}{1-2t_{\alpha^\vee}\cos\langle\xi,\alpha^\vee\rangle+t_{\alpha^\vee}^2}\,\alpha\qquad(\eta\in V),\label{hessian-dual}
\end{align}
\end{subequations}
and (as before) we denote the norm \eqref{norm-c} by $\mathcal{N}_c(\xi)$ and write $M_\lambda(\xi;t^{(c)})$ for the Macdonald spherical functions \eqref{msf-decomposition} so as to make the dependence of their parameters on the level $c$ explicit. Notice that every $\mu\in P^{+}$ belongs to $\hat P_c$ once $c\geq\langle\mu,\vartheta^\vee\rangle$. 

\subsection{Lattice approximation}
With the fundamental coweights $\omega_1^\vee,\ldots,\omega_n^\vee$ of $R_0$ \eqref{fundamental-weights}, let
\begin{equation}\label{parallelepiped}
\Lambda:=\{x\in V\mid 0\leq\langle x,\alpha_j\rangle<1,\ j=1,\ldots,n\}
\end{equation}
be the half-open fundamental parallelepiped of the lattice $P^\vee$, so that $\operatorname{Vol}(\Lambda)=\operatorname{Vol}(V/P^\vee)$, and for $x\in V$ let
\begin{equation}\label{floor}
\lfloor x\rfloor:=\sum_{j=1}^n\lfloor\langle x,\alpha_j\rangle\rfloor\,\omega_j^\vee\in P^\vee ,
\end{equation}
where $\lfloor\cdot\rfloor$ denotes the floor function on $\mathbb{R}$. Then $\lfloor x\rfloor=\lambda$ iff $x\in\lambda+\Lambda$, i.e. $V$ is partitioned into the cells $\lambda+\Lambda$, $\lambda\in P^\vee$.

\begin{lemma}[Riemann Sums]\label{riemann:lem}
For $c\in\mathbb{Z}_{>0}$, let $F_c:P_c\to\mathbb{C}$ be functions such that $S_F:=\sup_{c\in\mathbb{Z}_{>0}}\max_{\lambda\in P_c}|F_c(\lambda)|<\infty$ and such that $F(x):=\lim_{c\to\infty}F_c(\lfloor cx\rfloor)$ exists for every $x\in A$. Then
\begin{equation}\label{riemann}
\lim_{c\to\infty}\frac{1}{c^n}\sum_{\lambda\in P_c}F_c(\lambda)=\frac{1}{\operatorname{Vol}(\Lambda)}\int_{A}F(x)\,\text{d}x .
\end{equation}
\end{lemma}
\begin{proof}
Since the cells $(\lambda+\Lambda)/c$ have volume $c^{-n}\operatorname{Vol}(\Lambda)$ and $\lfloor cx\rfloor=\lambda$ on $(\lambda+\Lambda)/c$, one has
\begin{equation*}
\frac{1}{c^n}\sum_{\lambda\in P_c}F_c(\lambda)=\frac{1}{\operatorname{Vol}(\Lambda)}\int_V\tilde F_c(x)\,\text{d}x,\quad\text{with}\quad \tilde F_c(x):=\begin{cases}F_c(\lfloor cx\rfloor)&\text{if}\ \lfloor cx\rfloor\in P_c,\\ 0&\text{otherwise}.\end{cases}
\end{equation*}
The functions $\tilde F_c$ are uniformly bounded and supported in $\bar A+c^{-1}\Lambda\subset\bar A+\Lambda$ (as $\lfloor cx\rfloor\in P_c\subset c\bar A$ implies $cx\in c\bar A+\Lambda$, and $c^{-1}\Lambda\subset\Lambda$ by convexity of $\Lambda\ni0$), i.e. in a bounded set independent of $c$. For $x\in A$ one has $\lfloor cx\rfloor\in P_c$ for all $c\in\mathbb{Z}_{>0}$: the vector $\lfloor cx\rfloor$ is dominant, and $\langle\lfloor cx\rfloor,\varphi\rangle\leq\langle cx,\varphi\rangle<c$ because $\langle\omega_j^\vee,\varphi\rangle\geq0$.
Hence $\lim_{c\to\infty} \tilde F_c(x)= F(x)$ for $x\in A$. If $x\not\in\bar A$, then either $\langle x,\alpha_j\rangle<0$ for some $j$, in which case $\lfloor cx\rfloor$ is not dominant, or $x$ is dominant with $\langle x,\varphi\rangle>1$, in which case we see from  \eqref{floor} that  $\langle\lfloor cx\rfloor,\varphi\rangle\geq c\langle x,\varphi\rangle-\langle\rho(R_0^\vee),\varphi\rangle>c$ for $c$ sufficiently large 
(with $\rho(R_0^\vee)=\sum_j\omega_j^\vee$, cf. Section \ref{sec2}).  Here we used that
 $\lfloor y\rfloor>y-1$ for $y\in\mathbb{R}$ and $\langle\omega_j^\vee,\varphi\rangle\geq 0$. In both cases we find that $\tilde F_c(x)=0$ for $c$ large. Since the boundary of $A$ has measure zero, we have that $\tilde F_c\to\mathbf{1}_{A}F$ almost everywhere, so the assertion follows by dominated convergence with dominating function $S_F\,\mathbf{1}_{\bar A+\Lambda}$ (where $\mathbf{1}_X$ denotes the indicator function of $X\subset V$).
\end{proof}

\subsection{Convergence of the nodes and of the norms}

\begin{lemma}[Convergence of the Nodes]\label{nodes-limit:lem}
For any $\mu\in P^{+}$:
\begin{equation}\label{nodes-limit}
\lim_{c\to\infty}c\,\xi^{(c)}_\mu=\xi_\mu ,
\end{equation}
where $\xi_\mu$ denotes the solution \eqref{critical} of the Bethe Ansatz equations from Section \ref{sec2}.
\end{lemma}
\begin{proof}
For $c\geq\langle\mu,\vartheta^\vee\rangle$, the vector $\eta_c:=c\,\xi^{(c)}_\mu$ is the unique zero of the map
\begin{equation*}
\Gamma_c(\eta):=\nabla U^{(c)}_\mu(\eta/c)=\eta+\sum_{\alpha\in R_0^+}v_{\alpha^\vee}\bigl(\langle\eta,\alpha^\vee\rangle/c\bigr)\alpha-2\pi\bigl(\rho(R_0)+\mu\bigr) ,
\end{equation*}
with $v_{\alpha^\vee}$ taken at $t_{\alpha^\vee}=t^{(c)}_{\alpha^\vee}$ \eqref{t-coupling}, while $\xi_\mu$ is the unique zero of the map
\begin{equation*}
\Gamma(\eta):=\eta+2\sum_{\alpha\in R_0^+}\arctan\bigl(\langle\eta,\alpha^\vee\rangle/g_\alpha\bigr)\alpha-2\pi\bigl(\rho(R_0)+\mu\bigr)
\end{equation*}
 (cf. Eq. \eqref{critical}). The Jacobi matrix of $\Gamma_c$ is the symmetric matrix $c^{-1}H^{(c)}(\eta/c)\geq\mathrm{Id}$ \eqref{hessian-dual}, so that $\langle \Gamma_c(\eta)-\Gamma_c(\eta'),\eta-\eta'\rangle\geq|\eta-\eta'|^2$ for all $\eta,\eta'\in V$. With $\eta=\xi_\mu$ and $\eta'=\eta_c$ this gives
\begin{equation}\label{node-estimate}
|\xi_\mu-\eta_c|\leq|\Gamma_c(\xi_\mu)|=|\Gamma_c(\xi_\mu)-\Gamma(\xi_\mu)| .
\end{equation}
For $|s|<\pi$ one has $v_{\alpha^\vee}(s)=2\arctan\bigl(\frac{1+t_{\alpha^\vee}}{1-t_{\alpha^\vee}}\tan\frac s2\bigr)$, and for fixed $s\in\mathbb{R}$ and $c\to\infty$ (with $t_{\alpha^\vee}=e^{-g_\alpha/c}$) it follows that $\frac{1+t_{\alpha^\vee}}{1-t_{\alpha^\vee}}\tan\frac{s}{2c}\to\frac{s}{g_\alpha}$, i.e. $v_{\alpha^\vee}(s/c)\to2\arctan(s/g_\alpha)$. Hence $\Gamma_c(\xi_\mu)\to \Gamma(\xi_\mu)=0$,
and the lemma follows by \eqref{node-estimate}.
\end{proof}

\begin{lemma}[Convergence of the Norms]\label{norms-limit:lem}
For any $\mu\in P^{+}$:
\begin{equation}\label{norms-limit}
\lim_{c\to\infty}\frac{\mathcal{N}_c(\xi^{(c)}_\mu)}{c^n}=|P/Q|\,\mathcal{N}_\infty(\xi_\mu) ,
\end{equation}
i.e. $\lim_{c\to\infty}c^n\Delta_c(\xi^{(c)}_\mu)=|P/Q|^{-1}\Delta_\infty(\xi_\mu)$ (cf. \eqref{norm-c} and \eqref{weight-infty}).
Moreover, $\lim_{c\to\infty}C(w\xi_\mu^{(c)})=\mathcal{C}(w\xi_\mu)$ for all $w\in W_0$, where $C$ is the $c$-function \eqref{C-dual} with $t_{\alpha^\vee}=t_{\alpha^\vee}^{(c)}$.
\end{lemma}
\begin{proof}
By Lemma \ref{nodes-limit:lem}:
$\eta_c=c\,\xi^{(c)}_\mu\stackrel{c\to\infty}{\longrightarrow}\xi_\mu$. Since $\xi_\mu\in C$ \eqref{C}, it follows that as $c\to\infty$:
$s_c:=\langle w\eta_c,\alpha^\vee\rangle\to s:=\langle w\xi_\mu,\alpha^\vee\rangle\neq0$ for $\alpha\in R_0$, and thus
\begin{equation*}
\frac{1-t_{\alpha^\vee} e^{-\mathrm{i}s_c/c}}{1-e^{-\mathrm{i}s_c/c}}=\frac{1-e^{-(g_\alpha+\mathrm{i}s_c)/c}}{1-e^{-\mathrm{i}s_c/c}}\longrightarrow\frac{g_\alpha+\mathrm{i}s}{\mathrm{i}s}=\frac{s-\mathrm{i}g_\alpha}{s} .
\end{equation*}
This proves the second statement, and hence
\begin{equation}\label{Cc-limit}
\lim_{c\to\infty} C(\xi^{(c)}_\mu)C(-\xi^{(c)}_\mu)=\mathcal{C}(\xi_\mu)\mathcal{C}(-\xi_\mu).
\end{equation}
Moreover, for $\eta\in V$ one has
\begin{equation*}
\frac1c H^{(c)}(\eta_c/c)\,\eta=\eta+\sum_{\alpha\in R_0^+}\frac{c(1-t_{\alpha^\vee})\,(1+t_{\alpha^\vee})\,\langle\eta,\alpha^\vee\rangle}{c^2(1-t_{\alpha^\vee})^2+4t_{\alpha^\vee} c^2\sin^2\bigl(\langle\eta_c,\alpha^\vee\rangle/2c\bigr)}\,\alpha ,
\end{equation*}
where $c(1-t_{\alpha^\vee})\to g_\alpha$, $1+t_{\alpha^\vee}\to2$ and $4t_{\alpha^\vee} c^2\sin^2(\langle\eta_c,\alpha^\vee\rangle/2c)\to\langle\xi_\mu,\alpha^\vee\rangle^2$ for $c\to\infty$. Hence,
in this limit the rescaled Hessian tends to
\begin{equation*}
\eta+\sum_{\alpha\in R_0^+}\frac{2g_\alpha\langle\eta,\alpha^\vee\rangle}{g_\alpha^2+\langle\xi_\mu,\alpha^\vee\rangle^2}\,\alpha=H(\xi_\mu)\eta
\end{equation*}
(cf. Eq. \eqref{hessian}). Consequently,
\begin{equation}\label{Hc-limit}
\lim_{c\to\infty}c^{-n}\det H^{(c)}(\xi^{(c)}_\mu)=\det H(\xi_\mu),
\end{equation}
and \eqref{norms-limit} follows from \eqref{norm-c}, \eqref{Cc-limit} and \eqref{Hc-limit}, upon recalling that $\operatorname{Ind}(R_0^\vee,R_0)=|P/Q|$.
\end{proof}

\subsection{Proof of Theorem \ref{orthogonality:thm}}
Let $\mu,\nu\in P^{+}$ and let $c\geq\max(\langle\mu,\vartheta^\vee\rangle,\langle\nu,\vartheta^\vee\rangle)$, so that $\mu,\nu\in\hat P_c$. By Corollary \ref{dual-orthogonality:cor}, specialized at $t_{\alpha^\vee}=t^{(c)}_{\alpha^\vee}$, we get
\begin{equation}\label{dual-c}
\frac{1}{c^n}\sum_{\lambda\in P_c}M_\lambda(\xi^{(c)}_\mu;t^{(c)})\overline{M_\lambda(\xi^{(c)}_\nu;t^{(c)})}\,W_\lambda(t^{(c)})^{-1}=\delta_{\mu,\nu}\,\frac{\mathcal{N}_c(\xi^{(c)}_\mu)}{c^n} .
\end{equation}
We wish to apply Lemma \ref{riemann:lem} to the left-hand side, with $F_c(\lambda)$ given by the summand. Since $W_\lambda(t^{(c)})\geq1$ (as $t_w>0$ for all $w\in W_\lambda$, the parameters $t^{(c)}$ being positive, with $t_w=1$ if $\ell(w)=0$) and $|M_\lambda(\xi^{(c)}_\mu;t^{(c)})|\leq\sum_{w\in W_0}|C(w\xi^{(c)}_\mu)|$, which is bounded in $c$ by Lemma \ref{norms-limit:lem}, the functions $F_c$ are uniformly bounded as required by the lemma. Let $x\in A$ and $\lambda_c:=\lfloor cx\rfloor$. For $c$ sufficiently large, $\lambda_c$ lies in the interior of $A_c=c\bar A$ (as $\langle\lambda_c,\alpha_j\rangle=\lfloor c\langle x,\alpha_j\rangle\rfloor\geq1$ and $\langle\lambda_c,\varphi\rangle<c$), so its stabilizer $W_{\lambda_c}$ is trivial and $W_{\lambda_c}(t^{(c)})=1$. Moreover, $\lim_{c\to\infty}\lambda_c/c= x$ and $\lim_{c\to\infty}c\,\xi^{(c)}_\mu=\xi_\mu$ (cf. Lemma \ref{nodes-limit:lem}), so that
\begin{equation*}
M_{\lambda_c}(\xi^{(c)}_\mu;t^{(c)})=\sum_{w\in W_0}C(w\xi^{(c)}_\mu)\,e^{\mathrm{i}\langle w\,c\xi^{(c)}_\mu,\lambda_c/c\rangle}\stackrel{c\to\infty}{\longrightarrow}\sum_{w\in W_0}\mathcal{C}(w\xi_\mu)e^{\mathrm{i}\langle w\xi_\mu,x\rangle}=\psi_{\xi_\mu}(x)
\end{equation*}
by the second part of Lemma \ref{norms-limit:lem} (while the same statement holds with $\mu$ replaced by $\nu$). We thus conclude that
\begin{equation*}
\lim_{c\to\infty} F_c(\lfloor cx\rfloor)=\psi_{\xi_\mu}(x)\overline{\psi_{\xi_\nu}(x)},
\end{equation*}
whence Lemma \ref{riemann:lem} together with Lemma \ref{norms-limit:lem} turns the limit $c\to\infty$ of \eqref{dual-c} into
\begin{equation*}
\frac{1}{\operatorname{Vol}(\Lambda)}\int_{A}\psi_{\xi_\mu}(x)\overline{\psi_{\xi_\nu}(x)}\,\text{d}x=\delta_{\mu,\nu}\,|P/Q|\,\mathcal{N}_\infty(\xi_\mu) .
\end{equation*}
To complete the proof of Theorem \ref{orthogonality:thm} it suffices to note that
$\operatorname{Vol}(\Lambda)\,|P/Q|=\operatorname{Vol}(V/P^\vee)\,|P^\vee/Q^\vee|=\operatorname{Vol}(V/Q^\vee)=|W_0|\operatorname{Vol}(A)$. Indeed,
$\bar A$ is a fundamental domain for the affine Weyl group $W_0\ltimes\tau(Q^\vee)$ generated by the orthogonal reflections in the hyperplanes $\langle x,\alpha\rangle\in\mathbb{Z}$ ($\alpha\in R_0$), so a fundamental domain for $V/Q^\vee$ is made up of $|W_0|$ copies of $\bar A$. \qed

\begin{remark}\label{continuum:rmk}
We learn from the above analysis that, upon substituting $\lambda=\lfloor cx\rfloor$ and rescaling the spectral variable $\xi\to\xi/c$, the coupling \eqref{t-coupling} turns in the limit $c\to\infty$ the $c$-function of the Macdonald spherical functions into the $c$-function $\mathcal{C}$ \eqref{BAWF} of the Bethe Ansatz wave function, and the critical equation \eqref{critical-c} for the nodes at level $c$ into the critical equation \eqref{critical} for the Bethe Ansatz equations. The Gaudin-type norm formula \eqref{norm} for the repulsive Robin Laplacian thus arises as the scaling limit of the norm formula \eqref{norm-c} for the periodic Macdonald spherical functions. Notice also that the proof only uses the dual orthogonality relation of Corollary \ref{dual-orthogonality:cor} for the admissible pair $(R_0^\vee,R_0)$, in which both the orthogonality and the quadratic norms of the Bethe Ansatz eigenfunctions are encoded simultaneously.
\end{remark}


\begin{thebibliography}{0000000}


\bibitem[B80]{ber:spectres} P.H. B\'erard, Spectres et groupes cristallographiques. I. Domaines euclidiens. Invent. Math. {\bf 58} (1980), 179--199.

\bibitem[B68]{bou:groupes} N. Bourbaki, \emph{Groupes et Alg\`ebres de Lie, Chapitres 4--6}, Hermann, Paris, 1968.

\bibitem[BFK17]{buc-fre-ken:robin} D. Bucur, P. Freitas, and J. Kennedy, The Robin problem. In: \emph{Shape Optimization and Spectral Theory}, A. Henrot (ed.), De Gruyter Open, Warsaw, 2017, 78--119.

\bibitem[BDM08]{bus-die-maz:norm} M.D. Bustamante, J.F. van Diejen, and A.C. de la Maza, Norm formulae for the Bethe Ansatz on root systems of small rank. J. Phys. A {\bf 41} (2008), Paper No. 025202.

\bibitem[D04]{die:plancherel} J.F. van Diejen, On the Plancherel formula for the (discrete) Laplacian in a Weyl chamber with repulsive boundary conditions at the walls. Ann. Henri Poincar\'e {\bf 5} (2004), 135--168.

\bibitem[D06]{die:diagonalization} J.F. van Diejen, Diagonalization of an integrable discretization of the repulsive delta Bose gas on the circle. Comm. Math. Phys. {\bf 267} (2006), 451--476.

\bibitem[D07]{die:finite-dimensional} J.F. van Diejen, Finite-dimensional orthogonality structures for Hall--Littlewood polynomials. Acta Appl. Math. {\bf 99} (2007), 301--308.

\bibitem[D26]{die:gaudin} J.F. van Diejen, Gaudin's determinantal norm formula and Hall--Littlewood polynomials. Preprint (2026), \href{https://arxiv.org/abs/2611.30987}{arXiv:2611.30987}.

\bibitem[DE13]{die-ems:discrete} J.F. van Diejen and E. Emsiz, Discrete harmonic analysis on a Weyl alcove. J. Funct. Anal. {\bf 265} (2013), 1981--2038.

\bibitem[DE17]{die-ems:orthogonality} J.F. van Diejen and E. Emsiz, Orthogonality of Bethe Ansatz eigenfunctions for the Laplacian on a hyperoctahedral Weyl alcove. Comm. Math. Phys. {\bf 350} (2017), 1017--1067.

\bibitem[DEZ21]{die:affine} J.F. van Diejen, E. Emsiz, and I.N. Zurri\'an, Affine Pieri rule for periodic Macdonald spherical functions and fusion rings. Adv. Math. {\bf 392} (2021), Paper No. 108027.

\bibitem[D93]{dor:orthogonality} T.C. Dorlas, Orthogonality and completeness of the Bethe Ansatz eigenstates of the nonlinear Schroedinger model. Comm. Math. Phys. {\bf 154} (1993), 347--376.

\bibitem[E06]{ems:affine} E. Emsiz, \emph{Affine Weyl Groups and Integrable Systems with Delta-potentials}. PhD thesis, University of Amsterdam, 2006, ISBN 9057761599.

\bibitem[E10]{ems:completeness} E. Emsiz, Completeness of the Bethe Ansatz on Weyl alcoves. Lett. Math. Phys. {\bf 91} (2010), 61--70.

\bibitem[EOS06]{ems-opd-sto:periodic} E. Emsiz, E.M. Opdam, and J.V. Stokman, Periodic integrable systems with delta-potentials. Comm. Math. Phys. {\bf 264} (2006), 191--225.

\bibitem[FK14]{fok-kal:eigenvalues} A.S. Fokas and K. Kalimeris, Eigenvalues for the Laplace operator in the interior of an equilateral triangle. Comput. Methods Funct. Theory {\bf 14} (2014), 1--33.

\bibitem[G14]{gau:bethe} M. Gaudin, \emph{The Bethe Wavefunction}, translated from the French original (\emph{La Fonction d'Onde de Bethe}, Masson, Paris, 1983) by J.-S. Caux, Cambridge University Press, Cambridge, 2014.

\bibitem[GP00]{gec:characters} M. Geck and G. Pfeiffer, \emph{Characters of Finite Coxeter Groups and Iwahori--Hecke Algebras}, London Math. Soc. Monographs (N.S.) {\bf 21}, Oxford University Press, New York, 2000.

\bibitem[G60]{gir:relationship} M. Girardeau, Relationship between systems of impenetrable bosons and fermions in one dimension. J. Math. Phys. {\bf 1} (1960), 516--523.

\bibitem[GN13]{gre-ngu:geometrical} D.S. Grebenkov and B.-T. Nguyen, Geometrical structure of Laplacian eigenfunctions. SIAM Rev. {\bf 55} (2013), 601--667.

\bibitem[G82]{gut:integrable} E. Gutkin, Integrable systems with delta-potential. Duke Math. J. {\bf 49} (1982), 1--21.

\bibitem[GS79]{gut-sut:completely} E. Gutkin and B. Sutherland, Completely integrable systems and groups generated by reflections. Proc. Natl. Acad. Sci. USA {\bf 76} (1979), 6057--6059.

\bibitem[HO97]{hec:yang} G.J. Heckman and E.M. Opdam, Yang's system of particles and Hecke algebras. Ann. of Math. (2) {\bf 145} (1997), 139--173.

\bibitem[HP09]{hri-pat:discretization} J. Hrivn\'ak and J. Patera, On discretization of tori of compact simple Lie groups. J. Phys. A {\bf 42} (2009), Paper No. 385208.

\bibitem[HW16]{hri-wal:weight-lattice} J. Hrivn\'ak and M.A. Walton, Weight-lattice discretization of Weyl-orbit functions. J. Math. Phys. {\bf 57} (2016), Paper No. 083512.

\bibitem[H90]{hum:reflection} J.E. Humphreys, \emph{Reflection Groups and Coxeter Groups}, Cambridge Stud. Adv. Math. {\bf 29}, Cambridge University Press, Cambridge, 1990.

\bibitem[K90]{kac:infinite-dimensional} V.G. Kac, \emph{Infinite-Dimensional Lie Algebras}, third edition, Cambridge University Press, Cambridge, 1990.

\bibitem[K82]{kor:calculation} V.E. Korepin, Calculation of norms of Bethe wave functions. Comm. Math. Phys. {\bf 86} (1982), 391--418.

\bibitem[KBI93]{kor-bog-ize:quantum} V.E. Korepin, N.M. Bogoliubov, and A.G. Izergin, \emph{Quantum Inverse Scattering Method and Correlation Functions}, Cambridge University Press, Cambridge, 1993.

\bibitem[L33]{lam:memoire} G. Lam\'e, M\'emoire sur la propagation de la chaleur dans les poly\`edres. J. \'Ecole Polytechnique {\bf 22} (1833), 194--251.

\bibitem[LS17]{lau-siu:triangles} R.S. Laugesen and B.A. Siudeja, Triangles and other special domains. In: \emph{Shape Optimization and Spectral Theory}, A. Henrot (ed.), De Gruyter Open, Warsaw, 2017, 149--200.

\bibitem[LL63]{lie-lin:exact} E.H. Lieb and W. Liniger, Exact analysis of an interacting Bose gas. I. The general solution and the ground state. Phys. Rev. (2) {\bf 130} (1963), 1605--1616.

\bibitem[M68]{mac:spherical-functions} I.G. Macdonald, Spherical functions on a $\mathfrak{p}$-adic Chevalley group. Bull. Amer. Math. Soc. {\bf 74} (1968), 520--525.

\bibitem[M71]{mac:spherical} I.G. Macdonald, \emph{Spherical Functions on a Group of $p$-adic Type}, Publications of the Ramanujan Institute {\bf 2}, University of Madras, Madras, 1971; second edition, by I.G. Macdonald and A.-M. Aubert, Lecture Notes in Math. {\bf 2392}, Springer, Cham, 2026.

\bibitem[M72]{mac:poincare} I.G. Macdonald, The Poincar\'e series of a Coxeter group. Math. Ann. {\bf 199} (1972), 161--174.

\bibitem[M01]{mac:orthogonal} I.G. Macdonald, Orthogonal polynomials associated with root systems. S\'em. Lothar. Combin. {\bf 45} (2000/01), Art. B45a.

\bibitem[M03]{mac:affine} I.G. Macdonald, \emph{Affine Hecke Algebras and Orthogonal Polynomials}, Cambridge University Press, Cambridge, 2003.

\bibitem[M11]{mcc:laplacian} B.J. McCartin, \emph{Laplacian Eigenstructure of the Equilateral Triangle}, Hikari Ltd., Ruse, 2011.

\bibitem[MP11]{moo-pat:cubature} R.V. Moody and J. Patera, Cubature formulae for orthogonal polynomials in terms of elements of finite order of compact simple Lie groups. Adv. in Appl. Math. {\bf 47} (2011), 509--535.

\bibitem[NR03]{nel-ram:kostka} K. Nelsen and A. Ram, Kostka--Foulkes polynomials and Macdonald spherical functions. In: \emph{Surveys in Combinatorics}, C.D. Wensley (ed.), London Math. Soc. Lecture Note Ser. {\bf 307}, Cambridge University Press, Cambridge, 2003, 325--370.

\bibitem[P80]{pin:eigenvalues} M.A. Pinsky, The eigenvalues of an equilateral triangle. SIAM J. Math. Anal. {\bf 11} (1980), 819--827.

\bibitem[P85]{pin:completeness} M.A. Pinsky, Completeness of the eigenfunctions of the equilateral triangle. SIAM J. Math. Anal. {\bf 16} (1985), 848--851.

\bibitem[R+21]{row:crystallographic} J. Rowlett, M. Blom, H. Nordell, O. Thim, and J. Vahnberg, Crystallographic groups, strictly tessellating polytopes, and analytic eigenfunctions. Amer. Math. Monthly {\bf 128} (2021), 387--406.

\bibitem[RW22]{rud-wig:robin} Z. Rudnick and I. Wigman, On the Robin spectrum for the equilateral triangle. J. Phys. A {\bf 55} (2022), Paper No. 254004.

\bibitem[YY69]{yan-yan:thermodynamics} C.N. Yang and C.P. Yang, Thermodynamics of a one-dimensional system of bosons with repulsive delta-function interaction. J. Math. Phys. {\bf 10} (1969), 1115--1122.

\end{thebibliography}
\end{document}